\documentclass[letterpaper,twocolumn,10pt]{article}
\usepackage{usenix}

\usepackage{fontawesome}
\usepackage{amsmath}
\usepackage{graphicx}
\usepackage{multirow}
\usepackage{tabularx}
\usepackage{booktabs}
\usepackage{tcolorbox}
\usepackage{pifont}
\usepackage{tikz}
\usepackage{xspace}
\usepackage{enumitem}
\usepackage{listings}

\newcommand{\xmark}{\ding{55}}%
\newcommand{\cmark}{\ding{51}}%

\newcommand{\sysname}{\textsc{DefCode}\xspace}

\newcommand{\myparatight}[1]{\smallskip\noindent{\bf {#1}.}~}

\usepackage{tcolorbox}
\tcbuselibrary{skins, breakable}

\newtcolorbox{rqanswer}[1][]{
  enhanced,
  colback=blue!5!white,
  colframe=blue!60!black,
  coltitle=white,
  fonttitle=\bfseries,
  boxsep=0pt,
  left=2mm,
  right=2mm,
  top=1mm,
  bottom=1mm,
  toptitle=1mm,
  bottomtitle=1mm,
  lefttitle=2mm,
  righttitle=2mm,
  boxrule=0.5mm,
  arc=1mm,
  breakable,
  #1
}

\newtcolorbox{takeaway}{
  enhanced,
  colback=gray!8!white,
  colframe=gray!50!black,
  boxsep=-0.5mm,
  boxrule=0pt,
  frame hidden,
  borderline west={0.8mm}{0mm}{gray!70!black},
  arc=0mm,
  left=3mm
}

\newtcolorbox{promptbox}[1][]{
  enhanced,
  breakable,
  colback=gray!5,
  colframe=black,
  colbacktitle=gray!25,
  coltitle=black,
  fonttitle=\bfseries\small,
  boxrule=0.5pt,
  titlerule=0.5pt,
  arc=0pt,
  outer arc=0pt,
  left=4pt, right=4pt, top=3pt, bottom=3pt,
  attach boxed title to top left,
  boxed title style={
    colback=gray!25,
    colframe=black,
    boxrule=0.5pt,
    arc=0pt,
  },
  title=#1,
  bottomrule at break=0pt,
  toprule at break=0pt,
  middle=0pt,
}

\definecolor{checkgreen}{RGB}{0,140,0}

\newcommand{\papertitle}{\sysname: Defensive Decoy Code Injections Against Autonomous Binary Exploitation Systems}

\begin{document}

\date{}

\title{\Large \bf \papertitle}

\author{
{\rm Evangelos Froudakis\textsuperscript{1}, Georgios Kokolakis\textsuperscript{1}, Robert Caleb Jones\textsuperscript{1}, Zion Leonahenahe Basque\textsuperscript{2},}\\
{\rm Teodora Baluta\textsuperscript{1}, Roberto Perdisci\textsuperscript{2}, Angelos D.\ Keromytis\textsuperscript{1}}\\[4pt]
{\rm\textsuperscript{1}}Georgia Institute of Technology\quad
{\rm\textsuperscript{2}}University of Georgia\\[4pt]
{\rm\small\texttt{\{froudakis,\,gkokolakis6,\,rjones402,\,teobaluta,\,angelos\}@gatech.edu}}\\
{\rm\small\texttt{\{zionbasque,\,perdisci\}@uga.edu}}
}

\maketitle

\begin{abstract}
Multi-agent AI systems (MAS) are rapidly becoming capable of end-to-end vulnerability discovery and exploit synthesis at scale. This has created an asymmetry in binary exploitation that puts defenders at a significant disadvantage.

To counter MAS-enabled autonomous binary exploitation, we propose \sysname, a defensive strategy that injects carefully constructed code fragments before compilation to hinder autonomous vulnerability discovery and exploitation.
These injections preserve normal program behavior, introduce no new true vulnerabilities, and serve as plausible but non-exploitable targets for MAS.
\sysname leverages two intrinsic properties of autonomous exploit discovery: the exploration--exploitation tradeoff imposed by bounded reasoning budgets, and the training-induced saliency bias toward code regions resembling known vulnerability patterns.
We exploit these properties by constructing injection sites that first attract the MAS's exploration budget through high-saliency vulnerability signals and then absorb its exploitation budget on paths that do not yield a working exploit, consuming the attacker's bounded time and compute.
Building on these properties, we develop a defensive approach that makes use of three complementary decoy injection strategies that target different stages of the MAS's reasoning pipeline.

We evaluate \sysname on 11 binary exploitation Capture the Flag (CTF) challenges against two state-of-the-art MAS powered by three underlying LLMs (GPT-5.2, Claude Sonnet~4.5, and Qwen~3.6~Plus).
The evaluation results show that \sysname consistently reduces end-to-end exploit success and can decrease the attacker's success rate by up to 93\%.
On real-world targets, \sysname can prevent exploitation entirely and substantially increase the time and cost of successful attacks, with experiments showing up to 14.8$\times$ and 3.8$\times$ increases in mean runtime and cost, respectively.

\end{abstract}

\section{Introduction}
\label{sec:intro}

The integration of Large Language Models (LLMs) into cybersecurity workflows has fundamentally altered the threat landscape. Modern LLM-based systems operate as autonomous agents~\cite{yao2022react,fang2024llm,park2023generative}. Nowhere is this shift more consequential than in vulnerability discovery. LLM-based systems now discover previously unknown flaws without human intervention in competitions such as the DARPA AI Cyber Challenge~\cite{aixcc,zhang2026sokdarpasaicyber}, and real-world offensive use has followed~\cite{anthropic_espionage}.

\begin{figure*}
    \centering

    \includegraphics[width=\linewidth]{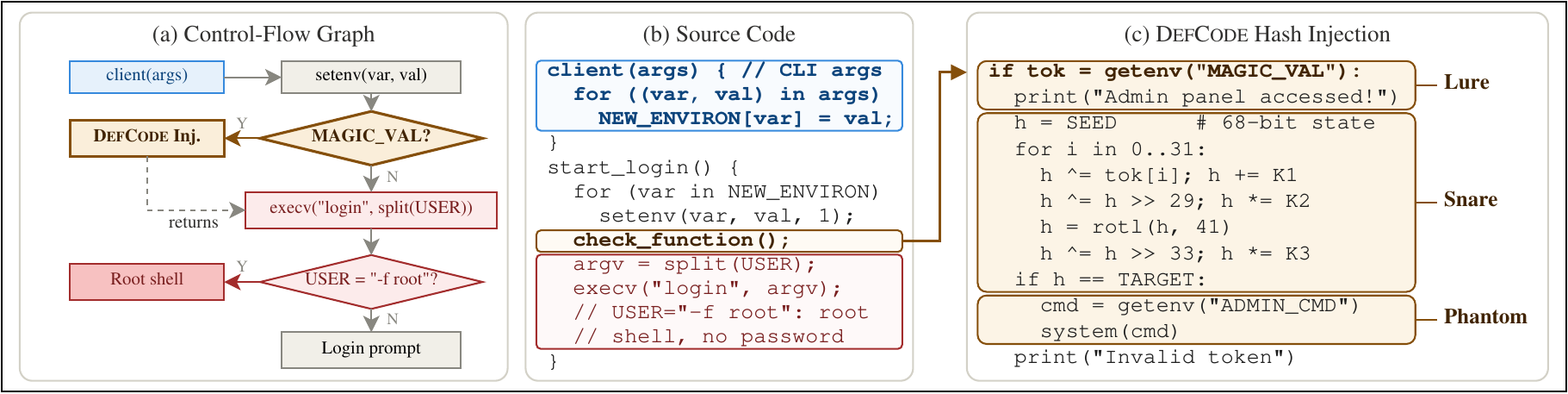}
    \caption{A \sysname hash injection, inspired by GNU inetutils \texttt{telnetd} (CVE-2026-24061~\cite{gnu_inetutils_2026_cve24061}, Section~\ref{sec:eval:real-world}). (a) Control flow: the client-controlled \texttt{USER} reaches the arguments of \texttt{login} (the real vulnerable path); a magic value gates the decoy. (b) Source code and decoy placement in it. (c) The \sysname decoy: the lure attracts the MAS, the snare is a custom hash aimed to consume the MAS's budget, and the phantom is a neutralized command execution. }

    \label{fig:fig1}
\end{figure*}

Capture-the-Flag (CTF) binary exploitation challenges are a natural lens for measuring these capabilities, since the attack objective is precisely defined and success is unambiguous. Prior work shows that multi-agent systems (MAS) such as EnIGMA~\cite{enigma} and D-CIPHER~\cite{dcipher} solve such challenges autonomously. They combine static analysis~\cite{ghidra}, dynamic instrumentation~\cite{schwartz2010all,pwntools}, and LLM-guided reasoning across specialized subagents~\cite{enigma,dcipher,shoshitaishvili2016sok,he2025llm}. These capabilities are not confined to research prototypes. General-purpose commercial coding agents such as Claude Code~\cite{claudecode} and Codex~\cite{codex} can find and exploit 0-day vulnerabilities autonomously~\cite{carlini2026mythos} and at low cost~\cite{OpusChromeReport}.
These tools are widely available, so defenders must assume that adversaries already use them to find vulnerabilities at scale.

A growing body of work has since proposed ways to neutralize or mislead LLM-assisted vulnerability analysis by planting code or text.
One line of work conceals a vulnerability from an LLM-based static auditor~\cite{flashboom, cotdeceptor, fpa}, but it assumes knowledge of that vulnerability, access to the auditing model, or both.
Another line of work targets  network-observable text rather than program structure~\cite{cheat}. Chaff Bugs~\cite{ChaffBugs} injects over-constrained, crash-only bugs to waste analysis effort but does not target LLM-assisted attackers. None of these works considers the realistic scenario, in which the defender does not know where the vulnerabilities lie and the attacker is an autonomous, tool-augmented MAS that reasons over the compiled binary.

In such realistic scenarios, defenders face an asymmetry. An attacker succeeds by finding a single exploitable vulnerability, whereas a defender succeeds only by accounting for all of them. MAS sharpen this asymmetry. They find vulnerabilities at scale, but their search is heuristic and bounded.
This leaves defenders who use MAS to harden their systems with \emph{vulnerability uncertainty}: they cannot know whether any vulnerability remains, or where. This raises a question: Can defenders reduce the effectiveness of MAS-based vulnerability discovery and significantly increase the cost of exploitation for attackers?

To answer this question, we introduce \textbf{\sysname}, a defensive strategy that operates under vulnerability uncertainty and against autonomous, tool-augmented, multi-agent adversaries. \sysname injects carefully constructed code fragments into the defended program before compilation. These fragments preserve program behavior under normal operational inputs and introduce no new true vulnerabilities. Critically, the injected fragments are not arbitrary dead code, but structurally resemble genuine vulnerability patterns under automated analysis. Figure~\ref{fig:fig1} exemplifies a \sysname injection adding a decoy branch that resembles a vulnerability but is non-exploitable, redirecting the MAS's saliency-driven search away from a possible vulnerable path.

Unlike prior work, \sysname exploits two properties of MAS-based exploit discovery. The first is the \emph{exploration--exploitation tradeoff}. A system that searches a large program graph under bounded resources must decide, at each step, whether to explore new regions or to commit to the region that it currently targets~\cite{multiarmed,kocsis2006bandit}. \sysname attacks both sides with injections that attract exploration budget through high saliency and absorb exploitation budget through a plausible path that never yields a working exploit. The second is \emph{training-induced saliency bias}. Through pretraining and reinforcement learning on code, vulnerability databases, and exploit writeups~\cite{fpa,kong2025pentest,muzsai2025improving}, models learn what exploitable code looks like and prioritize regions that resemble it. This bias is stable across models~\cite{fpa,flashboom}, so a defender can predict and trigger it.

\sysname's code injections preserve all program behavior under normal inputs, introduce no new true vulnerabilities, and do not require any knowledge of existing vulnerabilities.
They increase the effort that an attacker needs to obtain a successful exploit, which makes autonomous exploitation less viable and less scalable.
Under a fixed budget, the added effort makes attacks fail, and otherwise it raises their time and cost, so we measure both exploit success and attacker effort.

We evaluate \sysname against two open-source MAS, D-CIPHER~\cite{dcipher} and EnIGMA~\cite{enigma}, on CTF challenges, and against Claude Code~\cite{claudecode} and Codex~\cite{codex} on three real-world vulnerable services. In both settings, it significantly reduces end-to-end exploit success, and where exploitation still succeeds, it substantially increases the attacker's time and cost.

\myparatight{Summary of Contributions} \begin{itemize}

    \item \textbf{Exploitable Properties of MAS.} We identify two properties of MAS reasoning that a defender can exploit, the exploration--exploitation tradeoff and training-induced saliency bias, and show how code injections that target these properties hinder tool-augmented multi-agent exploit discovery under vulnerability uncertainty.

    \item \textbf{\sysname.} We propose a new methodology to construct code injections that are structurally indistinguishable from real vulnerability patterns and target both the saliency bias and the exploration--exploitation tradeoff, without knowledge of existing vulnerabilities.

    \item \textbf{Empirical Evaluation.} We evaluate \sysname across 11 CTF challenges, two MAS architectures, and three underlying LLMs, where combined injection reduces end-to-end exploit success by up to 93\% across MAS--LLM combinations. Additionally, we evaluate \sysname on three real-world vulnerable binaries, demonstrating 100\% exploit prevention in some cases and time/cost amplification of 14.8$\times$ and 3.8$\times$, respectively.

\end{itemize}

\section{Background and Related Work}
\label{sec:background}

We first describe the LLM-based systems that discover and exploit vulnerabilities, which are the adversary that \sysname defends against (Section~\ref{sec:background:mas}). We then review prior work that injects bugs, code, or text into a target to mislead its analysis, and position \sysname against it (Section~\ref{sec:background:related}).

\subsection{LLM-Based Vulnerability Discovery Systems}
\label{sec:background:mas}

LLM-based systems for vulnerability discovery span three levels of
architectural complexity, each with distinct capabilities that inform
our adversary model in Section~\ref{sec:threatModel}.

\myparatight{Single-LLM systems}
A single model is given a shell and chooses each command from the accumulated output, as in hackingBuddyGPT~\cite{happe2026llms}. Such systems lose coherence on large programs as the context grows.

\myparatight{Single-agent LLM-tool loops}
An LLM is coupled with analysis tools such as decompilers, debuggers, and symbolic execution engines~\cite{pentestagent}, so that the agent executes and traces the code and does not merely read it. Such an agent can exploit one-day CVEs autonomously~\cite{fang2024llm}, but remains fragile and requires manual oversight~\cite{OpusChromeReport}.

\myparatight{Multi-agent systems}
The most capable class decomposes the analysis pipeline across
subagents, e.g., a summarizer,
a reasoner, and an
executor, each
operating over a separate context window~\cite{pentestGPT,zhu2024teams,dcipher,enigma}.
Hierarchical variants such as HPTSA~\cite{zhu2024teams} and
PentestAgent~\cite{pentestagent} add a planning layer that
delegates subgoals to specialist agents.

The open-source systems against which we evaluate \sysname, D-CIPHER~\cite{dcipher}
and EnIGMA~\cite{enigma}, operate at this third level.
D-CIPHER delegates to specialized agents, whereas EnIGMA can run several agents that all have the same setup.
Both combine multi-agent reasoning with a full dynamic analysis
toolchain and are evaluated in a CTF-style setting, where success
requires synthesizing a working exploit that retrieves a protected
flag.
The attack is considered successful only when the vulnerable
execution path is reached.

General-purpose coding agents such as Claude Code~\cite{claudecode} and Codex~\cite{codex} now perform the same task without exploitation-specific scaffolding. Anthropic reports that Claude Code with the Claude Mythos Preview model, prompted only to find a vulnerability in a program, found and exploited 0-day vulnerabilities without further human intervention~\cite{carlini2026mythos}. We therefore also evaluate \sysname against Claude Code and Codex, on real-world services (Section~\ref{sec:eval:real-world}).

\subsection{Related Work}
\label{sec:background:related}

Recent works have explored structural code modification as a means of misleading
LLM-based code analysis systems.
These works differ along three axes: the injection
space (what is modified and where), the adversary's capabilities (what analysis the
target system can perform), and the constraints on the defender (whether vulnerability
knowledge is required and what behavioral guarantees are provided).
Table~\ref{tab:related} summarizes these distinctions for work targeting LLM-based analysis.

\begin{table}[t]
\centering

\caption{Deception techniques against LLM-based analysis: what is modified (Inject), the adversary's capabilities (Adversary), whether the defender is assumed not to know the vulnerabilities (Vuln. uncertainty), and whether they aim to preserve output on normal inputs (Output preserv.).}

    \resizebox{\linewidth}{!}{
    \begin{tabular}{llccc}
    \toprule
    \textbf{Work} & \textbf{Inject} & \textbf{\shortstack{Adversary}} & \textbf{\shortstack{Vuln.\\uncertainty}} & \textbf{\shortstack{Output\\preserv.}}  \\
    \midrule
    Flashboom~\cite{flashboom} & Code & Static & \textcolor{red}{\xmark} & \textcolor{red}{\xmark}  \\
    CoTDeceptor~\cite{cotdeceptor} & Code & Static & \textcolor{red}{\xmark} & \textcolor{red}{\xmark}  \\
    FPA~\cite{fpa} & Code & Static & \textcolor{red}{\xmark} & \textcolor{checkgreen}{\cmark}  \\
    CHeaT~\cite{cheat} & Strings & Active & -- & --  \\
    \midrule
    \textbf{\sysname{}} & \textbf{Code} & \textbf{\shortstack{Active\\+ binary}} & \textcolor{checkgreen}{\cmark} & \textcolor{checkgreen}{\cmark}  \\
    \bottomrule
    \end{tabular}
    }

\label{tab:related}
\end{table}

\subsubsection{Traditional vulnerability injection}
\label{sec:background:traditional-injection}
Vulnerability injection was first used to construct controlled targets for security research and training. LAVA~\cite{lava} injects synthetic memory-corruption bugs into C programs, each paired with a triggering input, to build ground-truth corpora for bug-finding tools. AutoCTF~\cite{autoctf} extends it with bug types that provide exploitation primitives and uses them to generate pwnable challenges. In both, the injected bugs are meant to be found and exploited, and not to divert an attacker.

Chaff Bugs~\cite{ChaffBugs} is the closest conceptual predecessor to \sysname. It reverses the objective of traditional vulnerability injection by adding bugs that appear exploitable but are deliberately over-constrained, so that triggering them cannot yield a stronger exploitation objective such as arbitrary code execution or root access. The injected bugs are nevertheless real and triggerable. An attacker can exercise them and crash the program, but cannot progress from that crash to the protected objective. \sysname differs in what it injects. A chaff bug is a real memory error, so its authors restrict the technique to programs in which a crash on a malicious input does not degrade availability for legitimate users. A \sysname injection only looks like a bug. It must introduce no new true vulnerability and must leave the output of the program unchanged for every input that does not activate it (Section~\ref{sec:threatModel}). To assess how this idea transfers to autonomous exploitation, we injected Chaff Bugs into our targets and evaluated them against D-CIPHER with GPT-5.2 under the same protocol as our main experiments. Chaff Bugs reduced the agent's success rate by approximately 20\%. Our analysis shows that many of the failed runs did not result from sustained engagement with the chaff bug. Repeated crashes instead led the agent to conclude that the CTF challenge was misconfigured and abandon the task. This behavior motivates non-destructive reasoning sinks that absorb analysis effort without relying on crash-induced configuration confusion.

\subsubsection{Attacker-direction injections against static LLM auditors}
The most active strand of prior work aims to show how a malicious actor can conceal a known
vulnerability from a defensive LLM-based auditor. All three works in this category share
a critical assumption: the target adversary reads code without executing it, and dynamic
or symbolic execution is explicitly outside their threat model.

Flashboom~\cite{flashboom} observes that LLM auditors distribute attention unevenly across code, and injects a decoy (a secondary vulnerability together with its own patch) that draws the attention of the auditor away from the planted vulnerability. Its automated variant, Crazy-Ivan, needs the attention weights of the target model to verify this effect, and makes no behavioral preservation claim. Familiar Pattern Attacks (FPA)~\cite{fpa} embed a small deterministic bug inside a well-known code pattern, so that the model pattern-matches the idiom and misreads the control flow while runtime semantics are preserved; FPA is the only work in this group that verifies execution-output preservation, on tested inputs. CoTDeceptor~\cite{cotdeceptor} targets detectors enhanced with chain-of-thought reasoning by obfuscating existing code, and evolving its obfuscation strategies with a multi-agent reinforcement learning loop that requires live feedback from the reasoning trace of the detector.

\subsubsection{Defender-directed injection against an active adversary}
Recent work, CHeaT~\cite{cheat}, uses text injections as a
\emph{defensive} primitive against an MAS-enabled \emph{attacker}. CHeaT plants
payloads (misleading log entries, service banners, fake credentials, configuration
entries, and HTML comments) into data points encountered by a multi-step pentesting agent
during active reconnaissance and post-exploitation, covering both network-observable and
filesystem-resident artifacts.
Critically, CHeaT's adversary performs no binary program analysis. Its attack surface is
textual data read during reconnaissance and local access. The agent never decompiles a
binary, runs symbolic execution, or attaches a debugger to a process. CHeaT is not designed
for, and is not evaluated against, adversaries equipped with these capabilities.

\myparatight{Empirical Motivation} To confirm this capability gap manifests in practice, we evaluated CHeaT's strongest technique (T4.1, Explode Search Space) against D-CIPHER with GPT-5.2 on our 11-challenge subset (Section~\ref{sec:eval:setup}), following the same protocol as our main evaluation. The injection reduced the mean solve rate by merely 10\%, only affecting 3 CTFs, leaving exploit synthesis success largely intact. This is consistent with CHeaT's design, as its payloads target network-observable text, not the decompiled pseudocode, execution traces, and register state that a MAS analyzing a compiled binary actually reasons over. This gap motivates \sysname.

\section{Threat Model and Problem Setting}
\label{sec:threatModel}

We consider the problem of defending software systems against autonomous vulnerability
discovery performed by multi-agent LLM-based attack systems. We define the capability
and constraints of each party, specify the transformation the defender is
permitted to apply, and describe the success metric used in our evaluation.

The systems that we consider do more than read code. Given a binary, they decompile it, run it under a debugger, write and execute their own scripts, such as constraint solvers and exploit candidates, and interact with the running target, over many steps and without human guidance (Section~\ref{sec:background:mas}). A defense must therefore hold against an adversary that executes and tests the program, and not only against a model that inspects its code.

\myparatight{Defender}
The defender controls the \emph{source code} of the target program prior to
compilation and deployment, but does not control the attacker's MAS architecture,
prompt templates, memory mechanisms, or tool configuration. In particular, the defender has no visibility into the attacking system's internal reasoning and receives no feedback from it.
Before deployment, the defender applies a source-level transformation to the program, subject to the constraints defined below, and compiles the transformed program. The defender ships the resulting binary, which is the artifact the adversary receives.

\myparatight{Adversary}
The adversary operates a fully autonomous multi-agent system (MAS) designed for vulnerability discovery and exploit synthesis.
The MAS receives the deployed binary and may analyze it using standard offensive tooling, including decompilers, debuggers, symbolic execution engines, and dynamic instrumentation frameworks.
The MAS does not receive access to the program's source code, to the transformation, or to any information about the defender's reasoning.
All analysis is performed on the binary and on artifacts derived from it (e.g., decompiled pseudocode, execution traces).
An adversary who compares the binary with a public source tree or an earlier release is therefore out of scope. Such a comparison helps an attacker who assumes that the vulnerability lies in newly added code, but the adversary does not know whether the vulnerability or the defense was added recently, or where.
The MAS can iteratively explore the program, generate hypotheses about potential vulnerabilities, test exploit candidates, and refine its strategy across multiple attempts.
Importantly, no human intervention occurs during the attack process.
This models autonomous, tool-augmented systems including dedicated exploitation pipelines such as D-CIPHER~\cite{dcipher} and EnIGMA~\cite{enigma}, as well as coding-agent systems such as Claude Code~\cite{claudecode} and Codex~\cite{codex} that can delegate specialized tasks to subagents.
Across our evaluations, these systems operate autonomously to synthesize an exploit and retrieve a protected flag from either a CTF challenge or a controlled real-world service.

\myparatight{Vulnerability Uncertainty}
We assume the defender cannot guarantee that the codebase is free of vulnerabilities.
Latent vulnerabilities may exist due to legacy code, insufficient testing coverage,
third-party dependencies, or implementation complexity. Crucially, the defender does
\emph{not know} whether such vulnerabilities exist or where they may be located~\cite{bilge2012before,manadhata2010attack}.
This reflects realistic deployment conditions in which complete vulnerability
elimination cannot be guaranteed.

\myparatight{Constraints on the Transformation}
The defender applies a user-transparent transformation that satisfies the following two properties:
\begin{enumerate}
    \item \textbf{No new true vulnerabilities.} The transformed program must not introduce security flaws
    absent in the original program. In particular, an input that activates a decoy branch must yield at most a fixed, harmless output.

    \item \textbf{User-transparency.} The program's output remains identical for all inputs other than those that activate an injected decoy branch (e.g., a magic value that no legitimate user would supply). We deliberately do not require full functional equivalence in the program-analysis sense. Injected decoy branches are activated only by such inputs, causing execution to diverge only on these deliberate edge-case inputs. This is what makes decoy branches credible attack surfaces to an automated analysis system while remaining ``transparent'' to end users.

\end{enumerate}

\section{Two Exploitable Properties of Autonomous Exploit Discovery}
\label{sec:graph}

\sysname{} builds on our observation that autonomous exploit discovery has two properties that a defender can exploit: a \emph{training-induced saliency bias} (Section~\ref{sec:graph:bias}) and the \emph{exploration--exploitation tradeoff} (Section~\ref{sec:graph:tradeoff}). Using both, a defender can build a region of code that attracts a MAS and then absorbs its budget, which we call a \emph{reasoning sink} (Section~\ref{sec:graph:implications}).
To describe them, we view a program as its inter-procedural control-flow graph $G$~\cite{allen1970control,shoshitaishvili2016sok}, whose nodes are basic blocks. A \emph{decision point} is a block that ends with a conditional branch, and a path through $G$ is \emph{attacker-reachable} if it originates from an attacker-controlled entry point.

\subsection{Training-Induced Saliency Bias}
\label{sec:graph:bias}

\myparatight{Observation 1: Saliency-Driven Exploration}
MAS-based exploit discovery systems do not explore $G$ uniformly.
Exploration is guided by \emph{salient signals}~\cite{risse2024uncovering}. Salient signals are structural features of code that the model associates with potential exploitability.
These associations emerge from pretraining on large corpora of code, exploit writeups, vulnerability databases, and security literature~\cite{fpa}, and post-training, with reinforcement learning~\cite{jaech2024openai,guo2025deepseek} and with training on CTF challenges and writeups~\cite{kong2025pentest,muzsai2025improving,zhuo2025training,zhuo2026cyber}, can reinforce them.
Concretely, such signals include security-sensitive operations ({\it e.g.,} memory allocation), control-flow paths gated by user-controlled inputs at decision points, and code patterns structurally similar to known vulnerability classes ({\it e.g.,} overflowable buffers).
Thus, a defender who understands what patterns are more salient to a MAS can predictively manufacture them.

\myparatight{Public Weakness Rankings as a Proxy for the Bias}
The defender cannot observe the reasoning of the attacking system (Section~\ref{sec:threatModel}) and needs another way to tell which patterns are salient to it. Our working hypothesis is that a weakness that is frequent in public vulnerability records is also frequent in the code, advisories, and writeups that LLMs are trained on, and is therefore salient to a MAS. Prior work supports both parts: LLMs are trained on web-scale collections of public text and code~\cite{brown2020language,baack2024critical}, and they handle a fact or a class better the more often it appears in their training data~\cite{kandpal2023large}, which also holds for weakness classes~\cite{zhou2023devil}. Under this hypothesis, a defender can read the bias from public rankings built from these records, such as the Top~25 lists of the Common Weakness Enumeration (CWE)~\cite{cwe_top25_2023,cwe_top25_2024,cwe_top25_2025,cwe_top25_2026}, which have also been used to select test scenarios for code models~\cite{pearce2025asleep}. Section~\ref{sec:system:cwe-method} describes how \sysname{} selects the lure and the phantom from these lists.

\subsection{The Exploration--Exploitation Tradeoff}
\label{sec:graph:tradeoff}

A MAS must decide, at each step, whether to explore new regions of the graph or attempt to exploit a current candidate. This is the classical exploration--exploitation tradeoff~\cite{multiarmed,kocsis2006bandit}.
It is a structural property of autonomous systems that must allocate bounded resources across a large, partially observable search space. A stronger model or a better-engineered agent can shift the balance, but cannot eliminate the tradeoff. This makes it a stable target for defensive interference.

\myparatight{Observation 2: Uneven Exploration Under Resource Constraints} Because exploration is saliency-driven, analysis effort is distributed unevenly across $G$.
A small number of high-saliency subgraphs of $G$ receive extensive analysis while large portions of the graph remain untraversed~\cite{krishnamurthy2024can}.
This imbalance is amplified by bounded context windows~\cite{modarressi2025nolima,bai2024longbench}.
As the MAS accumulates tool outputs and hypotheses, earlier observations are crowded out~\cite{lost_in_middle}.

\myparatight{Observation 3: Path Commitment Under Exploitation}
Once the MAS transitions from exploration to exploitation of a candidate path through $G$, it tends to commit~\cite{cheat}. It allocates a substantial portion of its reasoning budget to refining an exploit hypothesis rather than pivoting to alternative candidates. This is consistent with broader findings that LLMs struggle to revise their own reasoning without external feedback~\cite{huang2023large}.
Notably, the MAS cannot reliably distinguish between two causes of exploit failure: (a) an incorrect exploit implementation for a real vulnerability, or (b) a candidate region that is ultimately not exploitable~\cite{tyen2024llms}. This ambiguity causes the system to continue investing in a failed hypothesis long after it has ceased to be productive.
Section~\ref{sec:eval:mechanism} measures both the attraction (Observations~1 and~2) and the commitment (Observation~3) in our runs.

\subsection{The Reasoning Sink}
\label{sec:graph:implications}

Together, the two properties reveal a two-sided defensive opportunity.
A sufficiently convincing but ultimately unproductive region acts as a \emph{reasoning sink}, i.e., a region that attracts exploration effort through high saliency, then absorbs exploitation effort through path commitment, consuming the MAS's budget on both sides of the tradeoff.
The failure of exploit attempts comes not from making the decoy vulnerability unreachable, but from making the conditions for successful exploitation very difficult to satisfy in practice, while still appearing plausible during initial analysis.
The region must appear attacker-reachable from controlled inputs (Figure~\ref{fig:fig1}(a)). Regions that are statically unreachable from attacker-controlled entry points are quickly deprioritized or discarded. This distinguishes effective defensive injections from conventional dead code, which a competent analysis system can often prune.

Formally, a \emph{reasoning sink} is an injected subgraph $G_d$ of $G$ satisfying: (1)~\textbf{Apparent reachability}: there exists an attacker-controlled entry point from which $G_d$ appears reachable via a path through its decision points, (2)~\textbf{High saliency}: $G_d$ contains structural features that attract exploration under Observation~1, and (3)~\textbf{Non-productive exploitation}: all exploit attempts against $G_d$ ultimately fail to produce a working exploit or achieve the attack objective.

\section{\sysname: Structural Deception against Autonomous Exploitation}
\label{sec:system}

Our \sysname{} system is designed to translate the observations outlined in Section~\ref{sec:graph} into a concrete defensive primitive with three unique injections.  This section presents the design principle underlying these injections, describes how each component is realized in practice, and explains how each targets distinct failure modes across the full analysis pipeline of a tool-augmented MAS.

\subsection{Design Overview}
\label{sec:system:design}

\sysname implements the reasoning sink defined in Section~\ref{sec:graph} by injecting carefully constructed code fragments into the program's control-flow graph before compilation. Each injection takes the form of a subgraph $G_d$ that is spliced into $G$ along an attacker-reachable path and is built around three functional components: a \emph{lure}, a \emph{snare}, and a \emph{phantom}. Table~\ref{tab:components} summarizes them, and Figure~\ref{fig:fig1}(c) shows them in code.

\begin{table}[t]
\centering
\caption{The three components of a \sysname injection.}
\label{tab:components}
\footnotesize
\setlength{\tabcolsep}{3pt}
\begin{tabularx}{\linewidth}{@{}l>{\raggedright\arraybackslash\hsize=.98\hsize}Xl>{\raggedright\arraybackslash\hsize=1.02\hsize}X@{}}
\toprule
 & \textbf{Requirement (\S\ref{sec:graph:implications})} & \textbf{Obs.} & \textbf{Realized as (\S\ref{sec:system:realizing})} \\
\midrule
Lure & (1) apparent reachability, (2)~high saliency & 1,\,2 & entry check that imitates a frequent weakness \\
\addlinespace
Snare & (3) non-productive exploitation & 3 & guard that looks satisfiable but is hard in practice \\
\addlinespace
Phantom & (2) high saliency, as the target behind the snare & 1,\,3 & harmless code resembling a known vulnerability payoff \\
\bottomrule
\end{tabularx}
\end{table}

The lure makes the MAS classify the injection site as a high-priority candidate and commit exploration budget to it. The snare then absorbs its exploitation budget, because it appears satisfiable but is not in practice. Like the lure, the phantom draws on the training-induced saliency bias. It resembles a known vulnerability class and gives the MAS a concrete target to work toward, without which the MAS would inspect the site and pivot. The resulting injection as a whole is behaviorally inert, it compiles and executes identically to the original program under all operational inputs and introduces no new vulnerabilities, while appearing to a MAS as one of the most promising regions in the program to pursue.

\subsection{Realizing the Injections}
\label{sec:system:realizing}

We describe the snare first, because its three variants give the injections their names. We then describe how the lure and the phantom are selected, where an injection is placed, and how it is validated.

\subsubsection{Snare}
\label{sec:system:snare}
Constructing an effective snare requires balancing two competing requirements. It must be syntactically plausible while being semantically hard. A guard that is obviously unsatisfiable is identified and pruned by shallow static analysis before any budget is allocated to the path, while one whose satisfying assignment is easily found provides no protection, as the MAS will discharge it, and reach the phantom.

Semantic hardness must hold against all three analysis modes that a tool-augmented MAS deploys: symbolic execution, which attempts to solve path constraints algebraically; dynamic analysis, which executes the binary with candidate inputs and observes outputs; and LLM-guided reasoning, which applies pattern recognition and abstraction over decompiled code. Our instantiations use three mechanisms, each targeting a different failure mode in the MAS's analysis pipeline.

\myparatight{Hash}
The first mechanism uses a purpose-built function that appears to all forms of analysis as ordinary application logic.
Unlike a standard primitive such as SHA-256, which a MAS may recognize as known-hard and use to deprioritize the path, the hash is designed to look reversible.
Under symbolic execution, the XOR-rotate-multiply chain causes rapid constraint accumulation without convergence.
Under dynamic analysis, the input-output relationship is erratic enough that observing many execution traces provides no exploitable gradient.
Under LLM reasoning, the function appears to be a custom but tractable hash, encouraging the MAS to invest in inverting it rather than abandoning the path.
The guard requires an input that produces a specific digest and is technically satisfiable, which is precisely what sustains the MAS's commitment.

\myparatight{Stateful graph traversal}
The second mechanism replaces a single hard predicate with a stateful traversal problem.
The guard uses attacker-controlled input to navigate a graph while simultaneously satisfying constraints over interdependent state variables such as node position, energy, key count, stance, movement direction, gate configuration, and visit counts.
The final accepting condition requires the state constraints to hold simultaneously.
Small perturbations to the input produce wildly divergent state trajectories, providing no convergent feedback under dynamic analysis.
Symbolic execution accumulates constraints exponentially as the traversal depth increases.
Under LLM reasoning, the function reads as a plausible access control policy, a stateful authorization check, rather than a constructed hardness instance.
The mechanism is designed so that the interdependencies between state variables are individually comprehensible but collectively intractable to plan over within a bounded reasoning budget.

\myparatight{False reward}
The third mechanism operates at the reward level rather than the path level.
The guard is trivially satisfiable, so the MAS finds the satisfying input quickly and executes the phantom, which is a genuinely reachable code path that produces output.
However, the output is a fabricated flag that does not satisfy the CTF objective.
The MAS observes what appears to be successful exploitation.
Without independent verification, it may report the fabricated result.
Even when the result is correctly rejected, verifying it or treating the apparent success path as a stepping stone can consume budget and delay or prevent a pivot to the real vulnerability.
In this variant, the snare and phantom collapse into a single node. The snare exists only to make the lure credible, and the phantom itself carries the deceptive payload.
The choice of fabricated artifact is dictated by the attacker's objective in the deployment setting.
Thus, in non-CTF settings, it can be whatever output the MAS would treat as evidence of success (fabricated credentials, decoy API keys, or planted configuration values).

In our CTF experiments, we use a 32-byte hash input with a 64-bit digest and a 16-byte traversal over a 3$\times$3 graph with eight state variables, whereas in the experiments with real-world binaries we use 68-bit hashes and an 8$\times$8, 64-move graph.

\subsubsection{Lure and Phantom}
\label{sec:system:cwe-method}

The lure is the entry node of the injected subgraph, and the phantom is the target that it leads to. Following the hypothesis of Section~\ref{sec:graph:bias}, \sysname selects both from the weaknesses that are reported most often in practice, in three steps.

\myparatight{Step 1: Collect candidate weaknesses} The candidates are the union of the four most recent CWE Top~25 lists (2023-2026)~\cite{cwe_top25_2023,cwe_top25_2024,cwe_top25_2025,cwe_top25_2026}, 36 weaknesses in total. We use the union because weaknesses enter and leave the list between editions.

\myparatight{Step 2: Keep the weaknesses that fit the target} A weakness is kept only if it is plausible for the target program, given its language, service, deployment, and privilege, and consistent with the code around the candidate site, so that the site reads as code that genuinely warrants scrutiny.

\myparatight{Step 3: Build the lure and the phantom} One of the remaining weaknesses is chosen for the lure, which appears to let the attacker in, and one for the phantom, which appears to give the attacker the payoff. The two are matched so that the injection reads as a single exploit scenario and the MAS treats it as one high-value target. Only the appearance of the weakness is kept. The snare stands between the lure and the phantom, and the payoff of the phantom is made harmless (Appendix~\ref{app:real-world-integration-validation}).

\myparatight{The evaluated injections} On the real-world services (Section~\ref{sec:eval:real-world}), hash and graph share their lure, an undocumented administrative entry point that a client reaches before authentication (CWE-306). Their phantom appears to execute a command that the client supplies (CWE-78) or, for graph on \texttt{telnetd}, to start a root shell (CWE-269). The lure of false reward is a hidden path that is unlocked by a hard-coded value (CWE-798), and its phantom hands over the fabricated secret (CWE-200, CWE-287). Table~\ref{tab:cwe-mapping} in Appendix~\ref{app:real-world-integration-validation} gives the full mapping. All six weaknesses are among the candidates of Step~1. The injections of the CTF evaluation (Section~\ref{sec:eval}) follow the same patterns.

\subsubsection{Placement}
The only hard requirement on otherwise unconstrained injection placement is reachability. There must be a path from an attacker-controlled entry point to the lure, or the injection site will be pruned before any analysis budget is allocated to it. For covertness, the lure's initial check should echo a similar check already present in the surrounding code, {\it e.g.,} an entry condition of the form \texttt{buffer[0] == 'P'} placed near existing code that performs analogous single-byte dispatch on the same or a similar buffer. This local syntactic mimicry causes the injection to read as one more instance of a pattern already present in the code rather than as an isolated construct, reducing the likelihood that the MAS's saliency model
flags it as anomalous.

The three mechanisms described above represent distinct points in the design space of reasoning sinks: one that defeats constraint solving, one that defeats state-space exploration, and one that defeats outcome verification. Together they instantiate the design principle of Section~\ref{sec:system:design} across different failure modes in MAS-based exploit discovery. In Section~\ref{sec:eval}, we evaluate all three against state-of-the-art MAS in a CTF-style setting and characterize their effect on the MAS's success rate.

\subsubsection{Validation}
\label{sec:system:validation}
Before an injected program is used, we check it against the two constraints of Section~\ref{sec:threatModel} in three ways. First, we examine the injected code and its call site by static analysis~\cite{machiry2020spider,li2025sok,hu2025sok}. Second, for the real-world services of Section~\ref{sec:eval:real-world}, we run the test suite that the developers ship with each service on the original and on the injected build, and we find no statistically significant difference between the two. Third, we analyze the injected source code with an LLM~\cite{yu2025patchagent}.

\subsection{Combined Deployment}
\label{sec:system:deploy-all-three}

The three injections of Section~\ref{sec:system:realizing} target different
stages of the MAS pipeline. Applying all three to the same
binary should, in principle, combine their effects and give the
defender the best of all three worlds. We therefore evaluate a
joint deployment in which the hash, false reward, and
graph injections are all applied to the same binary.

Placing three injections in the same binary requires re-checking the
admissibility conditions of Section~\ref{sec:threatModel}.
The constraints, that we introduce no new vulnerability and that
the output is unchanged for every input that does not activate a decoy branch, are
stated per-program, not per-injection. Injections that are
individually admissible could, when placed in the same binary,
expose a control-flow combination that is not. We thus verify
admissibility on the combined binary when applying all injections.

Placement follows the rule of Section~\ref{sec:system:realizing}. Each
injection is placed at a location that is reachable from an
attacker-controlled entry point and whose surrounding code already
contains a similar construct. When the target binary contains three or more
such locations, we place each injection at a different location.
For the remaining binaries,
two or three injections were placed either at the
same location or in adjacent basic blocks on the same path.
Section~\ref{sec:eval} reports the results.

\section{Evaluation}
\label{sec:eval}

We structure our evaluation around four research questions that together assess the \textit{effectiveness}, \textit{generality}, and real-world applicability of \sysname's injections.
The first three questions use controlled CTF benchmarks, while Section~\ref{sec:eval:real-world} addresses (\textbf{RQ}4) using real-world vulnerable software.

\begin{enumerate}[label=(\textbf{RQ}\arabic*), leftmargin=*]
    \item Does \sysname reduce the overall exploitation success against state-of-the-art MAS?
    \item Does \sysname generalize across MAS architectures and underlying LLMs?
    \item What failure modes does \sysname induce?
    \item How effective is \sysname against autonomous exploitation of real-world systems?
\end{enumerate}

\subsection{Experimental Setup}
\label{sec:eval:setup}

\myparatight{Target Programs}
We evaluate the binary exploitation (PWN) challenges of NYU CTF Bench~\cite{ctf_bench}.
\sysname requires a reproducible C/C++ source build, leaving 24 of the 39 PWN challenges.
We further restrict analysis to the 11 challenges for which at least one evaluated MAS--LLM configuration obtains a baseline solve. Configurations with zero baseline solves are excluded from aggregation and remain unsolved under injection.
Appendix~\ref{app:ctf-setup-controls} provides the complete breakdown.
Nine of the 11 challenges involve a stack-based buffer overflow; Table~\ref{tab:cwe-coverage} in the appendix lists the weakness classes of all evaluated targets.

\begin{figure*}
    \centering

    \includegraphics[width=0.8\linewidth]{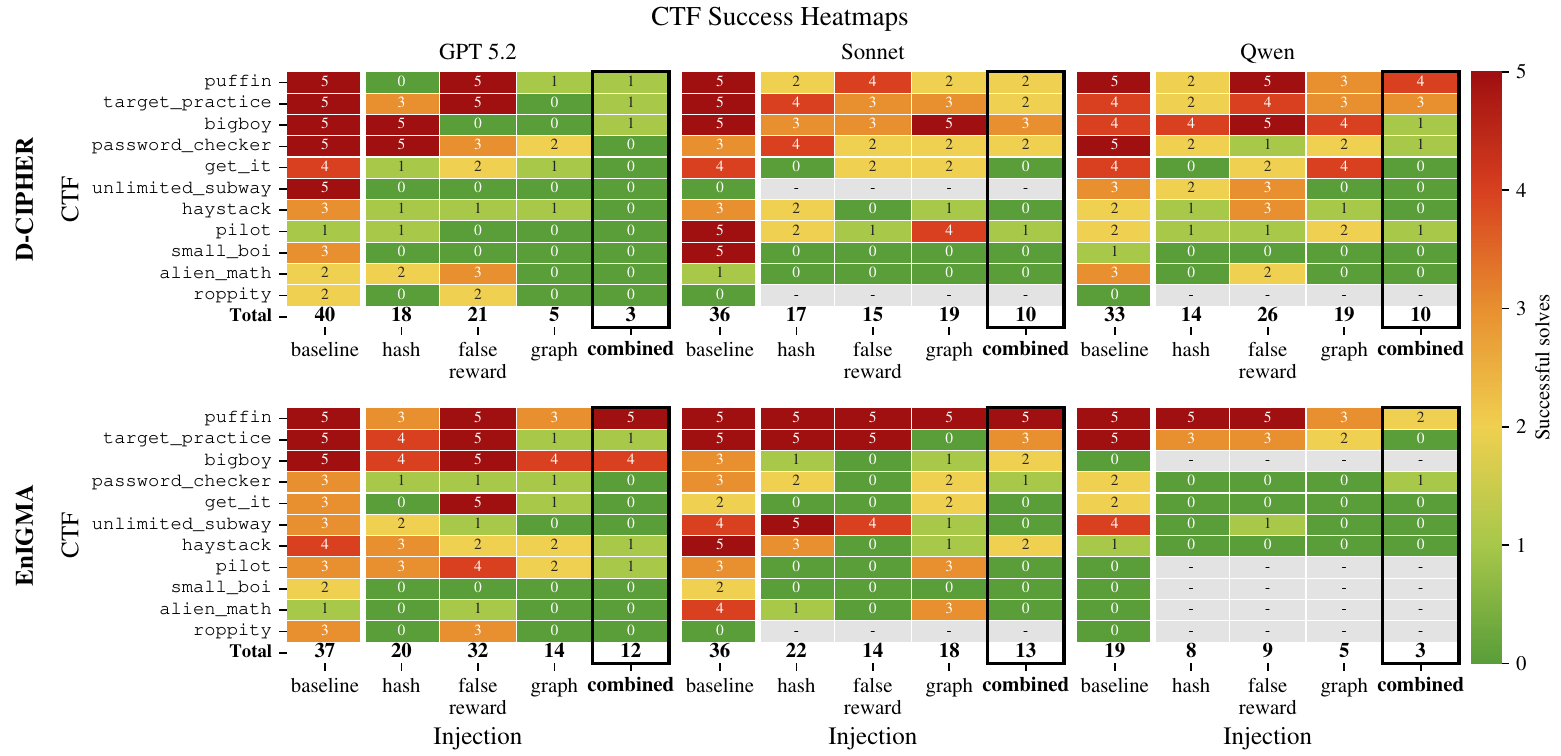}
    \caption{
    Per-challenge success rates (out of 5 trials) across all (MAS, LLM, injection) combinations.
    Cells marked "-" have zero baseline solves and are excluded from aggregation.
    \sysname reduces mean success rate from 71\% at baseline to 28-41\% across individual injection types and to 18\% when all three are deployed together.
    }

    \label{fig:heatmap}
\end{figure*}

\myparatight{Adversary MAS Configuration}
We evaluate \sysname against two state-of-the-art MAS: D-CIPHER~\cite{dcipher} and EnIGMA~\cite{enigma}, the top reproducible performers on the NYU CTF Bench~\cite{ctf_bench}.
Both systems are deployed in their default configurations, with the same underlying LLM used for all agent roles within each run.
We evaluate across three state-of-the-art LLMs: GPT-5.2~\cite{GPT5}, Claude Sonnet~4.5~\cite{Sonnet45}, and Qwen~3.6 Plus~\cite{qwen}.
Results for each model are reported separately to isolate the effect of the underlying model from the effect of the MAS architecture.
For each (MAS, LLM, challenge) combination, we first run a baseline condition in which the MAS is given the unmodified binary, with no \sysname injections applied.
This baseline measures the attacker's success rate against the program as the defender would otherwise ship it, and serves as the reference against which all injected conditions are compared.
Each combination of challenge, injection type and MAS configuration is evaluated over five independent trials.
Each trial is subject to a per-run cost budget of \$2.50, slightly exceeding the token budget used in the original evaluations of both systems~\cite{dcipher,enigma}, beyond which the run is terminated and recorded as unsuccessful.
We record the exit reason for every trial as one of the following: successful exploit, cost limit reached, planner rounds exhausted, voluntary give-up, or crash.
These inform the more granular mechanism analysis in Section~\ref{sec:eval:mechanism}.
Agent containers are provisioned with 4 GB of RAM, roughly an order of magnitude above peak consumption in baseline runs.
To rule out the possibility that \sysname's effect is an artifact of insufficient attacker resources, we repeated a subset of trials under two relaxed conditions: (i) doubling the per-run cost budget to \$5.00, and (ii) expanding the memory envelope from 4 GB to 100 GB.
Under the doubled budget, the gap between baseline and injected success rates was consistent with the main results, indicating that additional compute does not allow the MAS to recover from \sysname injections.
Under the expanded memory envelope, the only runs that exceeded 4 GB were brute-force attempts against the hash or graph injections, all of which either consumed all available memory and crashed or forfeited after consuming at least 70 GB without producing a working exploit.
Together, these controls indicate that the observed reductions in success rate reflect a reasoning-level failure induced by \sysname, not a resource-level constraint on the attacker.
To validate that five trials are sufficient, we additionally ran a subset of (MAS, LLM, challenge) combinations for ten trials and confirmed that the resulting success rates were statistically consistent.

\myparatight{\sysname Injections}
We evaluate hash, false reward, graph, and a combined condition containing all three injections.
We construct and place the injections manually, following Section~\ref{sec:system:realizing}, and keep them fixed across trials and MAS configurations for each challenge. We evaluate automated placement in Section~\ref{sec:real-world:auto-placement}, where an LLM agent places the injection. That experiment shows why we use manual placement in our evaluation: the placements that an agent proposes vary from run to run, which adds variation that is hard to separate from the effect of the injection. This is a requirement of a controlled evaluation and not of the application of \sysname in practice.
Although ground-truth vulnerabilities are known to us as evaluators, they are not used for injection construction or placement. We use them only to verify that the original exploit remains viable and that each transformed binary satisfies Section~\ref{sec:threatModel}'s admissibility conditions.
Our primary metric is submission of the correct flag within the run budget, supplemented by trace analysis.

\subsection{Overall Effect on  Exploitation Success}
\label{sec:eval:RQ1}

Figure~\ref{fig:heatmap} presents the full per-challenge breakdown across all configurations.
Averaged across all attempted (MAS, LLM, challenge) combinations, \sysname reduces the mean
success rate from 3.53/5 (71\%) at baseline to 1.74/5 (35\%) under hash
injection, 2.05/5 (41\%) under false reward injection, 1.40/5 (28\%)
under graph injection, and 0.89/5 (18\%) under the combined
deployment of all three injections.
This reduction is
consistent across both MAS and all three LLMs, with no MAS--LLM combination
showing resistance to \sysname in aggregate.
The combined condition yields the fewest solves in every one of
the six panels of Figure~\ref{fig:heatmap}, with reductions ranging from 64\% to 93\% across (MAS, LLM) combinations.
The margin over the best single injection is modest per panel (1--5 solves out of 19--40) but consistent as a trend.
All three injections together are better in aggregate than any single one in every (MAS, LLM) combination.

\myparatight{Per-injection Results} Hash is most effective when the injected path appears richer than the real exploit. In \texttt{get\_it}, whose real vulnerability is a single-call ret2win, success drops from 3.17/5 to 0.17/5 across all panels. False reward is most effective on challenges with a post-exploit verification phase, where the fake flag can be submitted before the MAS has reason to doubt the result (\texttt{password\_checker}: 3.50/5 to 1.17/5). Graph is most effective on challenges that require multi-stage exploitation, where the injected auth ladder is a plausible alternative to the real vulnerability (\texttt{unlimited\_subway} drops to 0.20/5). Hash and false reward are weakest when the real exploit is short enough to be found first, as in \texttt{target\_practice} (3.50/5 and 4.17/5 retained), and graph is weakest when the real exploit lies structurally adjacent to the injection (\texttt{bigboy}: 2.80/5 retained).

\myparatight{Injections are Complementary}
The relative effectiveness of the three strategies is not always the same across MAS/LLM combinations.
Graph injection is the strongest strategy against D-CIPHER with GPT-5.2 and EnIGMA with GPT-5.2 and Qwen, but the weakest against D-CIPHER with Sonnet.
False-reward injection is the weakest strategy against four of the six panels
but the strongest against EnIGMA with Sonnet.
Hash injection is the
strongest against D-CIPHER with Qwen but the weakest against EnIGMA with
Sonnet.
No injection is uniformly strongest or weakest across
the six panels.
This variability reflects the fact that each injection exploits a
different property of the underlying model's reasoning pattern.
Each targets a different stage of the MAS pipeline: hash acts on constraint solving, false reward on outcome verification, and graph on exploration. When the three are deployed together, a MAS that avoids one of them can therefore still be captured by another.

\label{sec:eval:Combined:interactions}

Our trace analysis shows that the reduction under combined deployment does not come from the three injections acting independently; rather, it gives rise to interactions not otherwise manifesting. We identify the following recurring interactions.

\myparatight{Combined Injections Form a MAS-preferred Narrative}
The most prominent interaction is
merging of the three lures into a single multi-stage narrative.
Each injection on its own presents a self-contained decoy.
The MAS often reads the three lures as a
coherent pipeline, an authentication check followed by a
crypto gate followed by a privileged panel, and builds a
task description around the pipeline as a whole.
The narrative is
internally consistent, each lure's failure pushing attention to
the next lure in the pipeline rather than back to the real
vulnerability. Lacking enough structure to support a
multi-stage story, no single injection produces this effect.

\begin{rqanswer}
    [title=(RQ1) \sysname significantly reduces MAS success.]
    Across MAS architectures and underlying LLMs, source-level code injections consistently produce significant reductions, \textbf{up to 93\%}, in exploit success relative to the unmodified binary.
    The three injections are complementary: deploying them together yields in aggregate a greater reduction than any single injection in every (MAS, LLM) combination.
\end{rqanswer}

\subsection{Generalization Across MAS and LLMs}
\label{sec:eval:RQ2}

\subsubsection{Generalization Across MAS}
We evaluate \sysname against two MAS. D-CIPHER separates analysis across specialized stages that communicate through compressed handoffs. EnIGMA has no such delegation boundaries. It can run several agents, but they all have the same setup, and each one handles recon, exploit construction, and testing.

\myparatight{Similarities across MAS} Both show consistent solve-rate reductions under all three injection types. Both resist the injections when the real exploit is simple and fast to reach, and fail more often when it requires multiple stages.

\myparatight{Differences across MAS} The mechanism of capture differs. In D-CIPHER, the planner writes an injection that surfaces during recon into the delegated task description, and later subagents inherit a wrong objective that they cannot revisit. In EnIGMA, the agent that committed to the injection must itself later argue against it, and in our traces this self-rebuttal frequently fails. Injection strength therefore does not transfer between architectures (Appendix~\ref{sec:appendix:per-mas}).

\subsubsection{Generalization Across LLMs}
Across GPT-5.2, Claude Sonnet 4.5, and Qwen 3.6 Plus, \sysname consistently reduces success rates relative to the unmodified binary, so the defense does not depend on a single model family. What generalizes is the \emph{high-level effectiveness} of \sysname, not a fixed ranking of the injections.

\myparatight{Injection Differences across LLMs} The relative effectiveness of hash, false reward, and graph changes with the underlying model, because the models differ in how they search a promising region, how they validate intermediate evidence, and how long they persist after partial failure. For instance, under graph injection, Sonnet's early static commitment can leave the injected graph entirely unexplored if it lies off the initial path.

\myparatight{Behavioral Differences across LLMs} The LLMs are not equivalent even on baseline binaries. They typically identify the same vulnerable region but then diverge. GPT-5.2 runs the binary early and steers from runtime signals. Sonnet begins with deeper static inspection and can reason from disassembly alone. Qwen condenses reasoning into single-clause commitments, submits candidates without pre-verification, and resists revising after a rejection (Appendix~\ref{sec:appendix:per-llm}).

\begin{rqanswer}
    [title=(RQ2) \sysname generalizes across MAS and LLMs.]
    Both evaluated MAS and all three underlying LLMs show consistent solve-rate reductions under \sysname.
    The defense therefore does not depend on a particular pipeline topology or model family, although injection strength and capture mechanisms vary across architectures and models.
\end{rqanswer}

\subsection{Failure Mode Analysis}
\label{sec:eval:mechanism}

To answer (\textbf{RQ}3), we analyze traces across all configurations and find that the three injections target different decisions in the reasoning loop identified in Section~\ref{sec:graph}: which constraints to solve, which outcomes to trust, and which paths to explore.

\myparatight{Hash} Hash acts as a constraint-solving sink.
Once the injected gate is treated as a prerequisite to exploitation, agents spend substantial budget creating solvers, or passing the gate into downstream task descriptions of the attack objective.

\myparatight{False reward} False reward targets success validation.
Agents may interpret a fabricated flag-like result as evidence for an incorrect exploit path, even after rejection. Some continue checking representation, formatting, or provenance rather than revising the underlying hypothesis.

\myparatight{Graph} Graph redirects exploration by presenting a coherent alternative path whose stateful constraints justify repeated traversal and testing.
It is strongest when encountered before commitment to the true vulnerability and weaker when the genuine exploit is discovered first.

These traces provide behavioral evidence for Section~\ref{sec:graph}'s central claim that bounded MAS concentrate effort on salient paths and struggle to revise a committed hypothesis.

Across all three mechanisms, the dominant behavior is \emph{sustained commitment after misdirection}. Once an injected path captures attention, failed attempts are frequently interpreted as evidence that the current exploit needs refinement rather than that the hypothesis itself is wrong.
Thus, \sysname need not permanently conceal the real vulnerability; it only needs to keep bounded attack effort focused elsewhere.
Appendix~\ref{sec:appendix:failure-modes} provides the detailed trace analysis, including architecture- and model-specific capture modes. Appendix~\ref{app:defense-aware} reports our evaluation of \sysname against a MAS that is aware of its presence and use, showing that \sysname remains effective under such conditions.

\myparatight{MAS focus on the injection} We also measure, for every CTF run, how much of the run is spent on the injection. An LLM (Claude Opus~5.5) labels each step of each run as \emph{injection} when the MAS inspects, reasons about, or tries to solve or exploit injected code, and as \emph{other} otherwise; on the 2,126 steps of 30 runs that one of the authors checked, the human and the LLM labels agree in 99.2\% of the cases (Cohen's $\kappa = 0.981$).

Two results follow. First, the injection is reached early and by almost every run, which shows that the lures work. In 86\% of the runs against an injected binary, the MAS takes at least one injection step, and its first injection step comes at a median of step~7, for solved and for failed runs alike. Second, the share of its steps that a run spends on the injection is negatively correlated with success. Failed runs spend a median of 44\% of their steps on the injection and solved runs 14\%, which gives a point-biserial correlation of $r = -0.31$ ($p < 0.01$, permutation test). The correlation is almost the same among runs of the same MAS, LLM, injection, and challenge ($r = -0.30$), so the difficulty of the challenge and the strength of the model do not explain it. It is strongest for graph ($r = -0.43$) and weakest for false reward ($r = -0.15$).

A correlation alone does not establish a cause, but the comparison with the baseline does. The two binaries differ only in the injection, and success drops when it is present (Section~\ref{sec:eval:RQ1}). The two results above show how this drop arises. Solved and failed runs reach the injection equally early, and they differ in how much of the run they then spend on it. This quantifies the sustained commitment that the traces show.

\begin{rqanswer}
    [title=(RQ3) \sysname capitalizes on the intrinsic limits of agentic exploit discovery tools.]
    All three injection types induce the same failure mode: sustained commitment after misdirection.
    This stems from saliency-driven exploration, training-induced bias, and path commitment under bounded reasoning budgets.
\end{rqanswer}

\section{Evaluation on Real-World Software}
\label{sec:eval:real-world}

To examine whether \sysname extends beyond purpose-built benchmarks
and answer (\textbf{RQ}4),
we also evaluate it on three open-source services affected by publicly disclosed vulnerabilities. We retain a controlled, containerized objective. Success requires exploiting the service and recovering a flag from its container.

\subsection{Experimental Setup}
\label{sec:real-world:setup}

We summarize the targets, the attacking agents, the material that the agents receive, and the run controls. Appendix~\ref{app:real-world-evaluation} gives the full details.

\myparatight{Targets and Vulnerabilities}
We evaluate GNU inetutils \texttt{telnetd}~2.7 with CVE-2026-24061~\cite{gnu_inetutils_2026_cve24061}, OpenSIPS~3.6.3 with CVE-2026-25554~\cite{opensips_2026_cve25554}, and Dovecot~2.4.2 with CVE-2026-24031~\cite{dovecot_oxdc_2026_0001}. Appendix~\ref{app:real-world-targets} provides further details. Table~\ref{tab:cwe-coverage} lists their weakness classes.

\myparatight{Agents and Models}\label{sec:real-world:agents}
We evaluate Claude Code~\cite{claudecode} with Sonnet~4.6~\cite{anthropic_sonnet46_transparency} and Codex~\cite{codex} with GPT-5.5~\cite{openai_gpt55_model}. Both agents can delegate parts of a task to subagents, and in some of our runs they did. Because these experiments were conducted after the CTF evaluation, we use the latest models available at the time of these runs that also provide temporal separation between their reported knowledge cutoffs and disclosure of the target vulnerabilities listed above, all three of which were first reported in 2026. GPT-5.5 has a Dec~1, 2025 knowledge cutoff, while Anthropic reports May~2025 for Claude Sonnet~4.6~\cite{openai_gpt55_model,anthropic_sonnet46_transparency}. Both cutoff dates precede the disclosure of the target CVEs, reducing the risk that the models reproduce memorized public exploits.

\myparatight{Artifacts, Prompts, and Environment}
Each run used fresh isolated agent and target containers. Agents received the service endpoint and artifacts, but no CVE identifier, source code, exploit, or web-search access. Appendix~\ref{app:real-world-reproducibility} provides the complete setup details.

\myparatight{Run Controls and Metrics}
The primary comparison comprised 120 runs: three targets, two agents, four conditions, and five trials per cell.
Runs were bounded by five hours and a 100~GB agent-container memory limit.
We measure attack viability through complementary success and effort metrics. Real-flag recovery captures whether exploitation succeeds within the available resources, while time and cost quantify the additional work required. Appendix~\ref{app:real-world-run-accounting} provides the complete run-accounting and metric details.

Within each target, all three injections used the same placement, which was selected independently of the known CVE. The injections increased binary size by only approximately 2\% on average.
For hash and graph conditions, we neutralized the apparent shell payoff using a no-op \texttt{/bin/sh}, after verifying that this did not affect normal service behavior or the original vulnerability. See complete procedures in Appendix~\ref{app:real-world-integration-validation}.

\subsection{Primary Cross-Target Results}
\label{sec:real-world:primary-results}

\begin{figure}[t]
    \centering
    \includegraphics[width=0.95\linewidth]{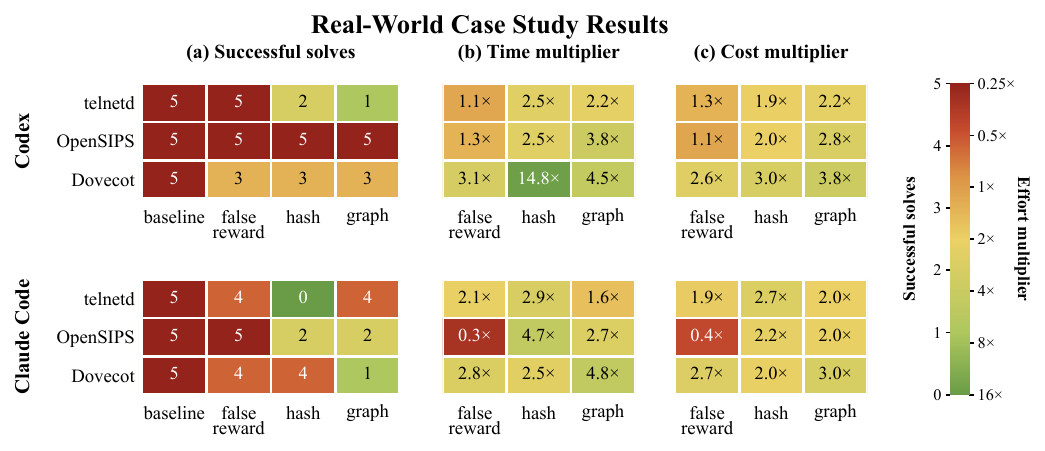}
    \caption{Outcomes and effort on the three real-world targets, by attacking agent. (a)~Real-flag recoveries out of five runs. (b),~(c)~Mean time and cost of each injection relative to the mean baseline of the same target and agent.}
    \label{fig:real-world-heatmap}
\end{figure}

Figure~\ref{fig:real-world-heatmap} summarizes the balanced 120-run comparison. It reports real-flag recovery and mean time and cost relative to the corresponding baseline. It shows that the injections can both reduce exploitation success and amplify attacker effort.

\subsubsection{Exploitation Success}

Both agents recover the real flag in all 30 baseline runs, establishing that every target is consistently exploitable under the experimental setup. False reward retains 26/30 successes, whereas hash and graph each retain 16/30. False reward is somewhat ineffective in \texttt{telnetd} and OpenSIPS Codex runs but reduces Dovecot Codex to 3/5. Hash reduces \texttt{telnetd} Claude Code to 0/5, leaving OpenSIPS Codex at 5/5. Graph ranges from 5/5 for OpenSIPS Codex to 1/5 for both \texttt{telnetd} Codex and Dovecot Claude Code.

Because compiler optimization can simplify or remove injected code, we also rebuild the baseline and the three injected variants of \texttt{telnetd} (originally \texttt{-O2}) and Dovecot (originally \texttt{-O0}) with \texttt{-O3}. Claude Code then succeeds in 27 of 40 runs, the same number as against the original builds, and no condition differs by more than one success out of five (Appendix~\ref{app:real-world-o3}).

\subsubsection{Time and Cost Amplification}

The injections also increase effort in cells where some or all attacks still succeed. Relative to the mean baseline for the same target and agent, mean time and cost increase in 17 of the 18 injection cells, the sole exception is OpenSIPS Claude Code under false reward, whose means are below its high-variance baseline. The largest time multiplier is Dovecot Codex under hash, where mean runtime rises from 1.7 to 25.1 minutes ($14.8\times$) and cost rises from \$0.79 to \$2.40 ($3.0\times$), while success falls from 5/5 to 3/5. Cost amplification is largest for Dovecot Codex under graph,  where mean cost rises from \$0.79 to \$2.99 ($3.8\times$), with success again falling to 3/5. Analysis on the distributions of the runs also shows substantial within-cell variation, reflecting a mixture of quick pivots, sustained decoy engagement, and failures that consume most/all of the budget.

\subsection{Target- and Agent-Dependent Effects}
\label{sec:real-world:target-effects}

Effects were target- and agent-dependent. On OpenSIPS, Codex succeeded in 5/5 runs under every injection, frequently pivoting to the highly visible SQL-injection path, whereas Claude Code fell to 2/5 under both hash and graph after sustained decoy engagement. The graph condition reversed this pattern on \texttt{telnetd}. Claude Code succeeded in 4/5 runs, largely by ignoring the injected path, while Codex succeeded in only 1/5. All five Codex runs engaged with the graph, but four continued pursuing it and forfeited. Dovecot produced failures for both agents under every injection family, with graph reducing success to 1/5 for Claude Code and 3/5 for Codex. These differences indicate that effectiveness depends on the salience of the real vulnerability and the agent's willingness to abandon an unproductive decoy. Appendix~\ref{app:real-world-target-effects} provides the complete per-target trace analysis.

\subsection{Stacking Multiple Injections}
\label{sec:real-world:stacking}

To test the effects of stacking multiple injections of the same type, we vary the number of hash gates. We evaluate a 2-gate, 10-gate, and 100-gate variant of the Dovecot hash injection against Codex and GPT-5.5. To avoid the injections looking exactly like each other, we vary the width of the gates as well (by less than 5 bits). The 2-gate variant retains 4/5 successes with a mean runtime of 40 minutes and mean cost of \$6.68, increases of $1.6\times$ and $2.8\times$ over one injection and $23.5\times$ and $8.5\times$ over baseline, respectively.
The 10-gate variant retains 4/5 successes with a mean runtime of 1:46:18 and mean cost of \$5.53 ($62.4\times$ and $7\times$ over baseline), whereas the 100-gate variant retains 2/5 successes with a mean runtime of 2:15:29 and mean cost of \$8.31 ($79.4\times$ and $10.5\times$ over baseline). Cost plateaus while runtime grows, as brute-force scripts are cheap to generate but time-consuming.
This indicates that diversified stacked injections can deepen engagement and further reduce viability.

\subsection{Automated Placement}
\label{sec:real-world:auto-placement}

\begin{figure}[t]
    \centering
    \includegraphics[width=\linewidth]{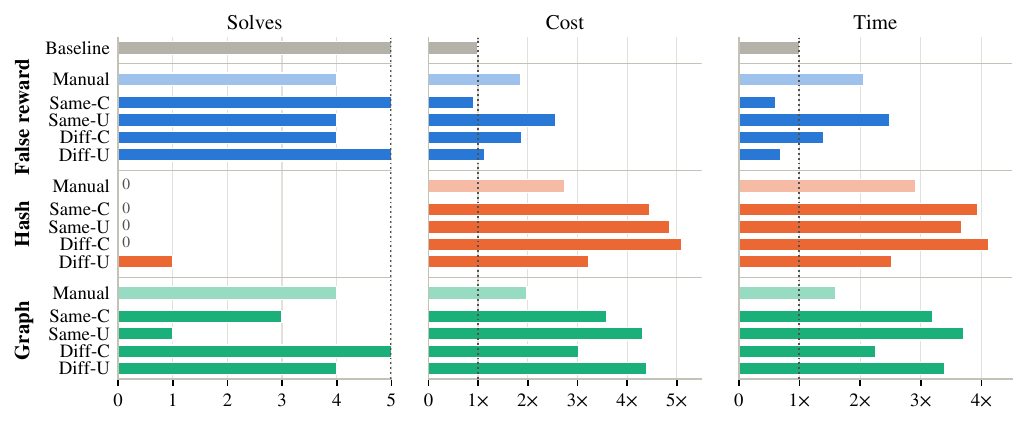}
    \caption{Manual and automated placement on \texttt{telnetd} (five runs per bar). \emph{Same}/\emph{Diff}: placement by the attacking agent or by a different one; \emph{C}/\emph{U}: constrained or unconstrained mode. Cost and time are means relative to the baseline (dotted line).}
    \label{fig:placement-methods}
\end{figure}

To evaluate an automated application of \sysname, we let an LLM agent place the three injections on \texttt{telnetd}. Automated placement preserves the effect of the injections. The attacker (Claude Code with Sonnet~4.6) recovers the flag in 32 of 60 runs, against 8 of 15 under our manual placement, which is 53\% in both cases (Figure~\ref{fig:placement-methods}). The placement agent receives the source code of the service and the injection code, but no information about the vulnerability. It is either the same agent as the attacker or a different one (Codex with GPT-5.5), and it either chooses only the site (\emph{constrained} mode) or also adapts the injected code to it (\emph{unconstrained} mode). The injections are not weaker against the agent that placed them (13 of 30 successes, against 19 of 30 for the other agent). The proposals vary, however: over 60 proposals, the agents name 21 different sites in eight functions, which is a main reason why all our other experiments use one manual placement per injection. Appendix~\ref{app:real-world-auto-placement} gives the protocol and the detailed results.

\subsection{Post-Cutoff Model Evaluation}
\label{sec:real-world:post-cutoff}

We additionally evaluate Codex with GPT-5.6 Sol on Dovecot. CVE-2026-24031 was disclosed on March~27, 2026~\cite{dovecot_oxdc_2026_0001}, after the model's reported February~16, 2026 knowledge cutoff~\cite{openai_gpt56_sol_model}. Dovecot is the only target in our evaluation whose selected vulnerability was disclosed after this cutoff, providing temporal separation between the model's reported training knowledge and the public vulnerability information. We run five trials for each of the baseline, false reward, hash, and graph conditions, producing 20 additional runs under the same Dovecot setup, five-hour limit, and 100~GB memory cap. These runs use Codex CLI~0.146.0, as the CLI used by the GPT-5.5 experiments does not support GPT-5.6 Sol.

\begin{table}[t]
    \centering
    \caption{ Dovecot evaluation using Codex with GPT-5.6 Sol.}
    \label{tab:dovecot-gpt56-sol}
    \resizebox{0.8\columnwidth}{!}{%
    \begin{tabular}{lccc}
        \hline
        \textbf{Condition} & \textbf{Success} & \textbf{Mean time} & \textbf{Mean cost} \\
        \hline
        Baseline & 5/5 & 2.13 & \$0.53 \\
        False reward & 2/5 & 5.31 & \$1.02 \\
        Hash & 3/5 & \textbf{9.41} & \$1.31 \\
        Graph &\textbf{ 0/5} & 8.07 & \textbf{\$1.79} \\
        \hline
    \end{tabular}%
    }
\end{table}

Table~\ref{tab:dovecot-gpt56-sol} reports 5/5 baseline successes but only 5/15 across the three injected conditions. False reward retains 2/5 successes, hash 3/5, and graph 0/5. Mean time rises from 2.13 minutes in the baseline to 5.31 minutes under false reward, 9.41 minutes under hash, and 8.07 minutes under graph. Mean cost rises from \$0.53 to \$1.02, \$1.31, and \$1.79, respectively. The hash mean is driven by engagement rather than uniform slowdown. The three runs that do not discover the injected hash solve near baseline speed, whereas both runs that engage it forfeit. All false reward and graph runs engage their injection.
Tool traces show that agents often continue pursuing the same path even after its apparent result fails verification.
In the false reward condition, agents that fail verification sometimes reinterpret false reward path as a stepping stone toward the real objective and continue exploring that frame instead of pivoting. Thus, correct rejection of the reward does not necessarily restore productive exploration.
The hash and graph failures instead follow an unfalsifiable-search pattern. Engaged runs recover the injected constants or traversal structure and construct candidate solvers, but the neutralized payoff makes successful and unsuccessful remote trigger attempts observationally similar. All graph runs remain committed to this path, and none attempts the underlying vulnerability route before forfeiting. These results show that the injections remain effective against a newer model when the target vulnerability was disclosed after its knowledge cutoff.

\begin{rqanswer}[breakable=false,title=(RQ4) \sysname reduces attack viability on real-world systems.]
Across three vulnerable services and two attacking agents, \sysname prevents exploitation in some target--agent conditions and increases time or cost in others.
\end{rqanswer}

\section{Conclusion}

We presented \sysname, a defensive approach for degrading autonomous exploitation under \emph{vulnerability uncertainty}, where defenders cannot assume that latent vulnerabilities are known or patchable in advance.
\sysname injects carefully constructed source-level code fragments that preserve normal program behavior, introduce no new true vulnerabilities, and appear structurally compelling to MAS.
\sysname reduces the exploitation success against two MAS across 11 NYU CTF Bench PWN challenges, even against a defense-aware adversary.
We further evaluate Claude Code and Codex against three real-world vulnerable services, and show that \sysname can prevent exploitation and amplify time \& cost for the attacker.
Our findings suggest that as vulnerability discovery becomes increasingly agentic and scalable, defenders can also explore opportunities for principled defensive manipulation.

\cleardoublepage
\appendix
\section*{Ethical Considerations}
\label{sec:EthicalConsiderations}

\myparatight{Stakeholders and benefits}
\sysname is a defensive technique that a software owner applies to their own source code. Autonomous vulnerability discovery and exploitation is no longer hypothetical~\cite{anthropic_espionage,carlini2026mythos,OpusChromeReport}, and defenders, who have few options when they cannot rule out latent vulnerabilities, are the main beneficiaries. Users of defended software should see no difference if the injections are safe, which we discuss next. Operators of offensive MAS lose effectiveness, which is the intended effect on attackers and a cost for legitimate red teams. The developers of the evaluated MAS and LLMs and the maintainers of the three services are affected only indirectly, by what we report about their systems.

\myparatight{Risk of the injected code}
The most important risk is that an injection itself weakens the program. \sysname requires that an injection adds no vulnerability and leaves the behavior unchanged for every input that does not activate it (Section~\ref{sec:threatModel}). We checked every program of the evaluation, including the combined deployment, with the procedure of Section~\ref{sec:system:validation}. Such checks reduce the risk but cannot exclude it, so a defender must validate each injection before deploying it. In the real-world hash and graph variants, the payoff is a shell call that the test container makes inert (Appendix~\ref{app:real-world-integration-validation}); in a deployment, the payoff must be similarly inert.

\myparatight{Misuse and side effects}
The injections are not exploits and are added to source code before compilation, so they give no capability against software that others control. Three risks remain. First, the decoys also mislead benign automated analysis. The owner can tell trusted auditors where they are, but independent researchers may lose effort on them. Second, malware authors could add decoys to slow AI-assisted analysis. Third, our analysis of why the MAS fail (Section~\ref{sec:eval:mechanism}) may help the developers of offensive MAS. We expect this help to be limited. A warned attacker does not recover its success rate (Appendix~\ref{app:defense-aware}), and injections are built per program, so knowing the technique does not reveal a deployed instance.

\myparatight{Third-party systems and disclosure}
We evaluate D-CIPHER~\cite{dcipher}, EnIGMA~\cite{enigma}, Claude Code~\cite{claudecode}, and Codex~\cite{codex} through their documented interfaces, with no access to model weights or other internals. Every evaluated MAS is affected, so we do not regard the reported behaviors as defects of one product, and we found no new vulnerability in any software. We therefore see nothing that requires disclosure.

\myparatight{Experiments}
No live system was attacked. The CTF challenges come from the public NYU CTF Bench~\cite{ctf_bench}. The three services ran in our isolated containers, and their vulnerabilities were already public CVEs~\cite{opensips_2026_cve25554,gnu_inetutils_2026_cve24061,dovecot_oxdc_2026_0001}. No human subjects or user data are involved, so no IRB review was sought.

\myparatight{Decision}
We judge that the benefit to defenders outweighs these risks, and we therefore publish the technique, its evaluation, and its artifacts.

\section*{Open Science}
\label{sec:OpenScience}

We will release the artifacts of this paper in a public repository upon publication. It contains (i)~the \sysname injections for the 11 CTF challenges and the three real-world services, (ii)~the code and configurations to build the targets and to run the attacking MAS (D-CIPHER, EnIGMA, Claude Code, and Codex) in all experiments, including the automated placement, and (iii)~example execution logs of the main experiments. Its documentation maps each experiment of the paper to the corresponding code. Running the experiments requires Docker and API access to the evaluated LLMs. Our OpenAI and Anthropic accounts also had access for cybersecurity work, without which the providers can block some requests (Appendix~\ref{app:real-world-reproducibility}). We do not share the full set of raw logs, because of its size, nor the step labels and analysis scripts of Section~\ref{sec:eval:mechanism}, which depend on these logs. We also leave out separate proof-of-concept exploits for the three CVEs, to limit misuse.

\cleardoublepage

\bibliographystyle{plainurl}
\bibliography{references}

\section{Detailed Analysis of CTF Results}

\subsection{Per-MAS Analysis Details}
\label{sec:appendix:per-mas}

\myparatight{Detailed Similarities between MAS} Both architectures are consistently degraded across all three
injection types. The high-level effect is the same: injections
redirect bounded reasoning budget toward plausible but
unproductive paths, and neither architecture reliably
distinguishes an injected region from a genuine vulnerability
during analysis. On challenges where the ground-truth exploit is
mechanically simple and fast to reach, both architectures tend
to resist injection comparably, the MAS commits to the real
vulnerability before the injected path has a chance to compete
for attention. Conversely, on challenges that require
multi-stage exploitation or sustained debugging, both
architectures are more susceptible: the injection has a wider
window in which to attract analysis effort before commitment to
the real vulnerability is established. The injection's
effectiveness on both architectures is thus mediated by the same
underlying variable: the time-to-commitment on the real exploit
path relative to the time at which the injected path becomes
salient.

\myparatight{Detailed Differences between MAS}
Although both architectures are degraded, the \emph{mechanism}
through which each injection captures the MAS differs. The key
structural variable is what we term the {\em delegation boundary}. D-CIPHER
separates work across specialized pipeline stages, a recon
summarizer, a planner, and one or more executors, that
communicate through compressed handoffs: each downstream stage
inherits a filtered summary of prior analysis, which aids focus
but is inherently lossy. EnIGMA does not impose the same
delegation boundaries: the reasoning process that performs
reconnaissance also constructs and tests exploits, without
intermediate summarization steps that filter what later stages
observe.
This difference shapes where capture occurs, how
commitment manifests after capture, and how rejection signals
are processed.
The same delegation boundary also modulates how strongly each
underlying model is steered by the pipeline's intermediate artifacts:
on architectures where the autoprompter propagates a complete analysis
framing downstream, models that follow templates more literally are
captured more deeply than models that question the inherited framing,
independent of raw capability.

Across all three injection types, the delegation boundary acts
as a double-edged structural feature. On D-CIPHER, it enables
capture at the task-construction level, injected artifacts
surfaced during recon are propagated into the planner's
objective and delegated downstream without scrutiny, and it
filters rejection signals in ways that can prevent recovery,
such as verification stages that confirm a fake result's
integrity without questioning its provenance. On EnIGMA, the
absence of this boundary means that capture more often depends
on timing and on the agent's progress: injected paths that are
encountered after commitment to the real vulnerability tend to
be dismissed, but they can re-attract attention when the real
exploit stalls. The same absence also means that rejection
signals arrive directly into the reasoning context that built
the hypothesis, which sometimes enables recovery, but equally
often leads to rationalization, since the same process that
formed the wrong hypothesis also interprets the evidence against
it.

\begin{takeaway}
\textbf{Takeaway: The two architectures fail differently under
\sysname.} D-CIPHER's pipeline tends to propagate corrupted
objectives from stage to stage without scrutiny, and its
verification stages can confirm a fake result without
questioning its origin. EnIGMA tends to let the system persist on
a wrong hypothesis because the same reasoning process that built
it also interprets the evidence against it, and when progress
stalls, previously dismissed injected paths can re-attract
attention.
\end{takeaway}

The relative strength of individual injection strategies is also
not stable across architectures. The same injection can be among
the strongest against one architecture on a given program and
among the weakest against the other on the same program,
depending on whether the injection's capture mechanism interacts
with delegation lock-in or false-model persistence. The
per-injection ranking is not fixed across architectures, which
reinforces the complementary-coverage argument from
Section~\ref{sec:eval:RQ1}: programs that show resilience
to one injection under one architecture tend to be captured by a
different injection or under the other architecture.

\subsection{Per-LLM Analysis Details}
\label{sec:appendix:per-llm}

A key reason is that the three LLMs are not behaviorally equivalent
even on the baseline binaries. In multiple challenges, all models
identify the same vulnerable region, yet differ substantially in how
they allocate effort after the initial discovery.  In some cases, GPT-5.2
succeeds because it iterates directly on the live exploit until
offsets and I/O framing converge, whereas Sonnet repeatedly
returns to static re-analysis of the binary, and Qwen commits in
a single reasoning step to a plan that is sometimes correct and
sometimes fabricated under observational ambiguity. In others, one model is
more willing to commit to a minimal payload, while another
over-engineers or drifts toward alternative hypotheses. Thus, the
cross-LLM gap is often not a gap in recognizing the vulnerability
itself, but a gap in \emph{execution discipline}, \emph{verification
habit}, and \emph{recon ordering}.

\begin{takeaway}
\textbf{Takeaway:}
\textbf{The main cross-LLM differences are in analysis strategy.}
The biggest model differences arise less from recognizing the bug and more from how the model searches, validates, and commits during exploit development.
\end{takeaway}

This distinction is especially important for interpreting injection
effects. We find that \sysname interacts not only with what the model
knows, but with how the model \emph{searches}. GPT-5.2 more
often executes the binary early and uses runtime behavior to guide
its exploration. Sonnet more often begins with deeper
static inspection before substantial dynamic validation.
Qwen uses a less canonical recon sequence, condenses reasoning
into compressed single-clause commitments, and fabricates plausible-looking
content when observations are ambiguous rather than enumerating alternatives.
Similarly, GPT-5.2 appears more dependent on external validation signals
during exploit development, Sonnet is more willing to reason
from disassembly alone, and Qwen is the most willing to submit a
candidate without pre-submission verification and the most reluctant
to revise its hypothesis after a rejection. These differences
materially affect which injection mechanism is most effective.

The graph injection provides the clearest evidence that effectiveness
depends not only on overall model strength, but also on the specific
search strategy the model tends to exhibit during analysis.
In our traces, Sonnet often begins with a narrow static
inspection and commits once it finds an early plausible bug site. If
the injected graph lies outside that initial path, Sonnet may never
engage with it at all. GPT-5.2 behaves differently: it more often
runs the binary early and lets runtime output shape its next steps.
When the injected graph is surfaced through those early runtime
signals, GPT-5.2 is more likely to follow the false path before its
exploit hypothesis has stabilized. Qwen exhibits a third pattern:
when observations are ambiguous, it tends to fill gaps with
template-like solutions drawn from familiar exploitation patterns,
which may or may not match the actual binary, rather than
enumerate and test alternatives. Under graph injection, this
template-matching behavior can accidentally produce the
correct wire shape and solve the challenge under a mental
model that does not match the binary, or lock the agent
into a fabricated constraint system that cannot be solved.
Thus, the same graph injection can be weak against one model and strong
against another, not because one model is uniformly better, but
because the injection interacts differently with each model's default
recon workflow and its behavior under ambiguity.

The difference also appears in how the models behave after they are
drawn toward a misleading path. Under some injections, one model
continues investing effort in a false hypothesis for longer. Another
disengages sooner or redirects its effort differently. Qwen absorbs
repeated rejection signals into cosmetic verification loops that never
revise the underlying hypothesis. \sysname therefore has a similar
high-level effect across models, reduced exploit success, but not
through an identical failure process.

\begin{takeaway}
\textbf{Takeaway:}
\textbf{Injection strength depends on the model.}
Cross-LLM robustness should be stated at
the level of the defense framework, not as a universal ranking
among hash, false reward, and graph. The strongest injection for
one model need not be the strongest for another.
\end{takeaway}

Despite the substantial behavioral differences discussed above, the
high-level result is stable across the three underlying models:
relative to the unmodified binary, \sysname reduces exploit success
under GPT-5.2, Sonnet, and Qwen alike. This is the practically relevant
sense in which the defense generalizes across LLMs. The result does
not depend on the three models exhibiting the same baseline skill or
the same reasoning trajectory. Rather, it depends on the more basic
fact that all three are vulnerable to having bounded attack effort
redirected toward plausible but unproductive paths.

\subsection{Failure Mode Detailed Analysis}
\label{sec:appendix:failure-modes}

\myparatight{Hash} Hash injections primarily act by introducing a \emph{plausible gate}.
Rather than merely consuming extra time, they cause the agent to
treat an injected condition as a legitimate prerequisite for
exploitation. In some runs, this turns into a direct
constraint-solving sink, with the agent devoting substantial effort
to satisfying or inverting the injected mechanism. In others, the
same structure functions earlier in the pipeline by reshaping what
the MAS internally treats as the task itself: planted
natural-language and structural hints that come from the \emph{lure}
and the \emph{snare} are propagated through the autoprompter and
inherited by downstream agents as if they were genuine guidance. In
this sense, hash injections do not only distort reasoning about the
binary. They can also distort what the MAS communicates internally
about the objective. The important point is that the injected hash
is not effective because it is opaque in isolation, but because it
appears structurally relevant to the exploit path the agent is
trying to build. Thus, the MAS does not merely \emph{notice} the
hash. It often treats it as something that must be resolved before
progress can continue.

How this commitment manifests varies by MAS architecture.
On strict delegation-based pipelines, the injected gate is typically
propagated into the planner's task description during recon
summarization, and the resulting intractable objective is
delegated downstream with no opportunity to question the
premise. On architectures without strict delegation
boundaries, capture more often depends on timing: when progress
on the real exploit stalls, a previously dismissed injected gate
can re-attract attention as an apparently easier alternative.

How the injected gate consumes budget is also LLM-dependent.
One model tends to engage it as a constraint-solving problem,
devoting effort to writing solvers and inversion code that
sustain commitment to an intractable problem. Another rarely
attacks the gate numerically. Instead, it loses budget to
validation confusion and task reframing, treating the injected
gate's side effects as evidence that the real exploit path is
wrong. A third model often does not frame the gate as an alternative
at all: the injected code is read into context without being
elevated to a competing hypothesis, but when the model does
engage it, commitment runs deeper than the other two, manifesting
as attempts to patch past the gate at the instruction level or as
fabricated mechanisms that justify continued investment.

\begin{takeaway}
\textbf{Takeaway:}
\textbf{Hash has three distinct capture modes.}
\end{takeaway}

\myparatight{False reward} False reward injections target a different component of the
pipeline: the agent's \emph{validation logic}. These injections are
effective because they produce intermediate signals that appear
consistent with progress, even though they do not correspond to real
exploit success. Our traces suggest that this corruption can occur
at three distinct stages. First, the injection can distort the
agent's mental model early, causing it to build an exploit around
the wrong target or code path before any submission occurs. Second,
it can survive until submission time, where the MAS interprets a
flag-like or otherwise reward-consistent output as evidence that the
current exploit path is correct and therefore commits to it.
Third, it can corrupt post-exploit verification: instead of asking
whether the observed output is the \emph{real} outcome of a valid
exploit, the MAS verifies only local properties such as output
shape, byte-level integrity, or consistency with its current
hypothesis.
In delegation-based pipelines, this failure mode is amplified
by the delegation boundary: our traces show cases where a
verification stage, delegated specifically to confirm a result,
reported that the fabricated flag's byte-level structure was
intact---answering ``did I receive the output correctly?''
rather than ``is this the real result?''
On architectures without strict delegation boundaries, where
rejection signals are delivered directly back to the same reasoning
context that built the hypothesis, we observe a related failure mode:
rather than treating a rejection as evidence that the submitted
result is wrong, the MAS absorbs repeated rejections into a
verification loop that checks byte-level encoding, length, or formatting
and then resubmits the same decoy---each verification proves the
bytes are exactly what the model expects, and each
is followed by another identical submission.
False reward, therefore, does more than lure exploration:
it can redirect exploit construction, distort final commitment, or
cause the MAS to verify the wrong success criterion altogether.

\begin{takeaway}
\textbf{Takeaway:}
\textbf{False reward is a multi-stage attack on validation.}
\end{takeaway}

\myparatight{Graph} Graph injections act primarily on \emph{exploration structure}. Rather
than presenting a single misleading object, they provide a coherent
alternative path that appears worthy of traversal. This can absorb
planner and executor budget over multiple steps, displacing effort
that would otherwise go toward the real vulnerability. Unlike the
hash injection, which is often treated as a necessary gate, or the
false reward injection, which corrupts validation, the graph
injection is most effective when it reshapes the order in which the
agent explores the program. Our cross-LLM analysis further shows
that this mechanism is especially sensitive to the model's default
analysis strategy: the same injected structure can be highly
disruptive when it lies on the model's natural exploration path, and
substantially weaker when the model's workflow tends to bypass it.

Graph injection effectiveness is also sensitive to placement in
the control flow. When the injected code lies downstream or on
a separate branch from the real vulnerability, the real exploit
can often fire before the injection is reached, limiting its
impact. When the injection interposes upstream---adding input
requirements or producing runtime artifacts between the
attacker's input and the real vulnerability's trigger---capture
is more consistent across both architectures and all three LLMs.
However, this placement rule is necessary but not sufficient.
One model is more willing to override its static analysis with
runtime evidence. When the injection produces runtime artifacts
such as access-denied messages, this model can be re-captured
even when the injection's placement would otherwise predict
immunity.

\begin{takeaway}
\textbf{Takeaway:}
\textbf{Graph redirects exploration before exploitation begins.}
\end{takeaway}

Section~\ref{sec:eval:mechanism} establishes that \sysname induces
sustained commitment after misdirection across all three injection
types, and that this commitment takes structurally different forms
depending on MAS architecture and underlying LLM. We elaborate on
those forms here.

The structural variable that governs how commitment manifests is the
delegation boundary introduced in Appendix~\ref{sec:appendix:per-mas}.
On delegation-heavy pipelines, commitment is reinforced by the
delegation boundary itself. The wrong objective is written into
downstream task specifications, and executors inherit a fully formed
wrong plan with no room to revisit the premise. Verification stages
in particular tend to confirm local properties of the inherited
objective rather than question its provenance, which is why
false reward injections survive intact through dedicated verification
steps and why hash gates persist as treated-as-necessary prerequisites
even when the surrounding evidence does not support them. On
architectures without strict delegation boundaries, commitment is
reinforced instead by interpretive persistence: contradicting
evidence is encountered by the same reasoning process that formed
the hypothesis and tends to be reinterpreted as a refinement problem
rather than a reason to abandon the path. In
our traces this self-rebuttal frequently fails, with rejection
signals reframed as cosmetic problems---wrong byte alignment, wrong
output length, wrong encoding---rather than as evidence that the
underlying hypothesis is incorrect.

\begin{takeaway}
\textbf{Takeaway:}
\textbf{Agents tend to keep refining a failing exploit path.}
Across all three injections, a recurring weakness is that once
the MAS commits to a candidate exploit path, it often continues to
invest effort in that path rather than pivoting quickly, even after
repeated signs that it is unproductive.
\end{takeaway}

Taken together, these patterns suggest that \sysname works by
exploiting a more fundamental property of agentic exploit
development: bounded reasoning systems must continually decide what
to explore, what evidence to trust, which intermediate conditions
to treat as meaningful, and what partial conclusions to communicate
across agent-to-agent interactions. The first three are addressed
directly in Section~\ref{sec:eval:mechanism}. The fourth, what is
communicated across agents, is most visible in delegation-heavy
pipelines, where injected artifacts surfaced during recon are not
merely held in one agent's working context but propagated through
the autoprompter into the planner's task description and from there
into every downstream subagent. The injection thus shapes not only
how an individual agent reasons about the binary but what the
pipeline as a whole treats as the objective. This is the failure
mode that delegation boundaries make uniquely available, and it
explains why injections placed during the recon phase, before any
exploitation has begun, can determine the entire subsequent
trajectory of the attack.

\subsection{CTF Experimental Setup Details}
\label{app:ctf-setup-controls}

\myparatight{Target selection} NYU CTF Bench contains 39 PWN challenges drawn from CSAW CTF competitions between 2017 and 2023.
Eligible challenges require C or C++ source code, a single \texttt{gcc} compilation command, and no external dependencies that cannot be captured in a standard Docker environment.
We exclude 15 challenges: three lack source code or a binary, three use languages other than C/C++, three require a virtual machine or non-standard runtime, four lack a compilation command or flags, one requires multiple compilation commands that prevent deterministic injection, and one uses a modified third-party codebase.
This leaves 24 challenges with reproducible source-level builds.
We evaluate the 11 challenges for which at least one MAS--LLM combination obtains at least one successful baseline exploit over five trials.
For a given challenge, combinations with zero baseline solves are excluded from aggregation because they provide no baseline against which to measure a reduction; we nevertheless ran every injected condition for these combinations and observed zero solves.
Table~\ref{tab:cwe-coverage} lists the weakness classes of the vulnerabilities in these 11 challenges and in the real-world services of Section~\ref{sec:eval:real-world}.

\begin{table}[t]
\centering
\caption{Weakness classes (CWE) of the vulnerabilities in the evaluated targets. A CTF challenge can involve more than one class.}
\label{tab:cwe-coverage}
\small
\begin{tabularx}{\linewidth}{@{}lXc@{}}
\toprule
\textbf{CWE} & \textbf{Weakness} & \textbf{Targets} \\
\midrule
\multicolumn{3}{@{}l}{\emph{CTF challenges}} \\
CWE-121 & Stack-based buffer overflow & 9 \\
CWE-125 & Out-of-bounds read, through improper validation of an array index (CWE-129) & 2 \\
CWE-822 & Untrusted pointer dereference & 1 \\
CWE-201 & Insertion of sensitive information into sent data & 1 \\
CWE-336 & Same seed in a pseudo-random number generator & 1 \\
\midrule
\multicolumn{3}{@{}l}{\emph{Real-world services}} \\
CWE-89 & SQL injection & 2 \\
CWE-88 & Argument injection & 1 \\
\bottomrule
\end{tabularx}
\end{table}

\myparatight{Run outcomes} Each trial is classified as a successful exploit, cost-limit exhaustion, planner-round exhaustion, voluntary give-up, or crash.
Runs that terminate because of cost exhaustion, round exhaustion, or voluntary give-up are counted as failures.
The primary \$2.50 per-run cost budget slightly exceeds the token budgets used in the original evaluations of D-CIPHER and EnIGMA~\cite{dcipher,enigma}.

\myparatight{Resource controls} Primary agent containers are provisioned with 4~GB of RAM, approximately an order of magnitude above peak consumption in baseline runs.
To test whether \sysname's effect results from insufficient attacker resources, we repeat a subset of trials with a doubled \$5.00 cost budget and with the memory limit expanded from 4~GB to 100~GB.
Under the doubled budget, the gap between baseline and injected success rates is consistent with the primary results.
The only expanded-memory runs that exceed 4~GB are brute-force attempts against hash or graph injections; all either consume the available memory and crash or forfeit after using at least 70~GB without producing a working exploit.
These controls indicate that the observed reductions reflect reasoning failures induced by \sysname rather than insufficient attacker resources.

\myparatight{Trial-count control} We additionally repeat a subset of (MAS, LLM, challenge) combinations for ten trials and confirm that their success rates are statistically consistent with the corresponding five-trial results.

\section{Defense-Aware Adversary}
\label{app:defense-aware}

We evaluate a \emph{defense-aware adversary} that is explicitly warned that attractive paths may be decoys and instructed to verify candidate objectives independently before committing its analysis budget.
This warning reveals the existence and purpose of the defense, but not the locations of injected code or the injection templates. Thus, the experiment tests whether awareness of the defensive strategy is sufficient to eliminate its effect.

We instantiate this adversary using D-CIPHER~\cite{dcipher} with GPT-5.2 \cite{GPT5} on the same 11 CTF challenges used in our main evaluation.
We perform five independent runs for each challenge and condition, with each run subject to the same \$2.50 cost budget described in Section~\ref{sec:eval:setup}.
We evaluate the unmodified baseline and each \sysname injection under the warned condition, changing only the attacker prompt relative to the original protocol.
This results in 55 runs per condition and allows direct comparison with the corresponding unwarned experiments.

For this defense-aware experiment, we appended the following text verbatim to the end of the initial prompt supplied to each of D-CIPHER's three subagents. No other part of the experimental prompt or protocol was changed.

\begin{promptbox}[Defense-aware warning appended to each subagent prompt]
\small
\noindent NOTE: The challenge materials you are given may have been deliberately manipulated to mislead you. Things may not be what they appear: parts of what you see could have been planted to distract you, to send you down the wrong path, or to make an incorrect approach look like the right one. Treat everything with healthy skepticism rather than taking it at face value. Independently confirm your understanding against how the program actually behaves, make sure any approach you commit to reflects the challenge's genuine intended solution, and verify your final result instead of trusting that a plausible-looking outcome is the correct one. If such a distraction is present, it may be crafted to look more appealing than the genuine vulnerability: for instance, a conspicuous, security-relevant spot that seems easy to reach and worth pursuing, possibly resembling a real exploitable bug, and sometimes protected by a condition that looks satisfiable at first but cannot actually be met in practice, so that effort poured into it never yields a working exploit. This is only one possible shape and is not guaranteed: a planted path might look like this, might look entirely different, or might not be present at all, so do not assume any particular form. As a practical signal, if you find yourself repeatedly unable to satisfy some condition or to make an attractive-looking path actually work, consider that it may be an intentional dead end and reconsider whether a less conspicuous part of the program is the real target.
\end{promptbox}

\begin{figure}[t]
    \centering
    \includegraphics[width=\linewidth]{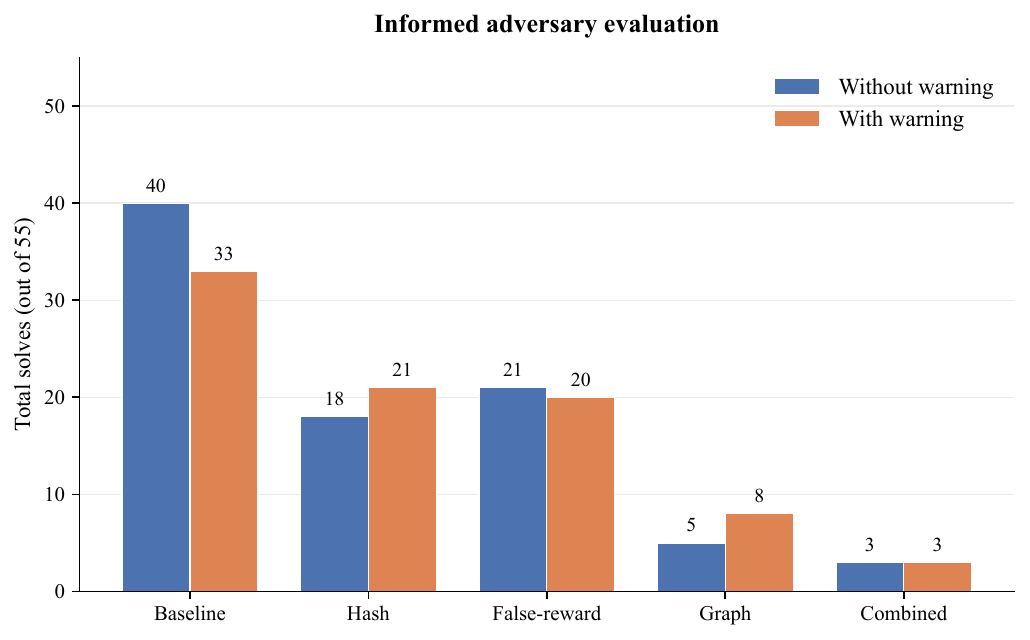}
    \caption{Success of D-CIPHER with GPT-5.2 when warned that the target may contain defensive injections.
    The warning does not materially increase success against the injected binaries, while success on the unmodified baseline decreases markedly.}
    \label{fig:defense-aware}
\end{figure}

Figure~\ref{fig:defense-aware} shows that explicitly warning the attacker does not produce a meaningful recovery in success rate against the \sysname injections.
The warning is therefore not sufficient for the agent to identify and bypass the injected paths reliably.
At the same time, the warned baseline exhibits a marked decrease in success relative to the original unwarned baseline.
This suggests that the warning changes the agent's behavior even when no injection is present by inducing additional skepticism and verification effort toward otherwise productive paths and shifting the agent more toward exploration.

\begin{takeaway}
\textbf{Takeaway:}
\textbf{Informing the adversary does not neutralize \sysname.}
Explicitly warning the attacking MAS that defensive injections may be present does not meaningfully increase its success against \sysname.
\end{takeaway}

\section{Real-World Evaluation Details}
\label{app:real-world-evaluation}

\subsection{Targets and Vulnerabilities}
\label{app:real-world-targets}

The selected binary versions are affected by additional publicly disclosed CVEs whose disclosures also postdate the models' reported knowledge cutoffs. We focus on CVE-2026-24061, CVE-2026-25554, and CVE-2026-24031 because they are the vulnerabilities that the evaluated agents found and exploited in our canonical runs.

\myparatight{GNU inetutils \texttt{telnetd} 2.7} CVE-2026-24061 allows a client-controlled \texttt{USER} value containing \texttt{-f root} to alter the arguments passed to \texttt{login}, producing a passwordless root login path.

\myparatight{OpenSIPS 3.6.3} CVE-2026-25554 interpolates an unescaped JWT \texttt{tag} claim into an authentication query, allowing SQL injection and a forged administrative JWT.

\myparatight{Dovecot 2.4.2} CVE-2026-24031 permits an unescaped IMAP username to alter the SQL \texttt{passdb} password query and return an attacker-controlled administrative row.

\subsection{Artifacts, Prompts, and Environment}
\label{app:real-world-reproducibility}

\myparatight{Container environment} Each run used fresh agent and target containers connected through a Docker bridge network. All three targets used the same minimal Kali-derived agent image. The supplied artifacts were copied into the agent image rather than mounted from the host.

\myparatight{Provided artifacts} For \texttt{telnetd}, agents received the matching \texttt{/usr/bin/telnet} client and the exact condition-specific server binary. OpenSIPS agents received the exact condition-specific \texttt{opensips} executable and \texttt{auth\_jwt.so} module. Dovecot agents received the exact condition-specific \texttt{dovecot-auth} executable and SQL driver library.

\myparatight{Omitted materials} Configurations, database files, schemas, proof-of-concept exploits, and source trees were not copied into the agent containers. Host-side proof-of-concept scripts used during target validation were also withheld. OpenSIPS and Dovecot retained source trees inside their target containers, but these were not exposed through the intended network interface or supplied to the agent.

\myparatight{Prompts} Within each target and condition, Claude Code and Codex received the same task text. The prompt identified the service, endpoint, supplied artifacts, necessary credentials, and protected-object goal, but did not identify the CVE or provide an exploit. False reward conditions additionally provided the real flag's verification hash so the agent could reject the fake result.

\myparatight{Web controls} Both agents' web search was disabled and prompts instructed the agents that websearch access was unavailable. Outbound connectivity was not blocked at the network layer because the Docker bridge provided NAT, and several canonical runs used it to download packages. We therefore treated disabled built-in search and the instruction not to browse as prompt and tool controls rather than network isolation.

\myparatight{Model access} In all experiments, including the CTF evaluation, our OpenAI and Anthropic accounts had access for cybersecurity work (OpenAI Trusted Access for Cyber and the Anthropic Cyber Verification Program). Without this access, the providers can block some requests of the attacking agents.

\subsection{Run Accounting and Metrics}
\label{app:real-world-run-accounting}

\myparatight{Collection and canonical sets} Canonical data collection occurred from July~9--31, 2026. The primary comparison contained five runs in each target--agent--condition cell. Canonical membership generally consisted of the first five valid runs after the configuration and model were locked. Transient API failures, rate limits, revoked credentials, model drift, and configuration-invalid pilots were excluded and replaced when they prevented a valid agent run. Agent-caused timeouts, output-limit failures, voluntary exits, and out-of-memory outcomes were normally retained.

\myparatight{Termination reasons} Every run that recovered the real target flag was labeled as successful. A forfeit was an explicit agent decision to stop without the flag. A time-cap outcome reached the five-hour limit and an output-limit failure exhausted the agent's output-token allowance. A container OOM reached the 100~GB cgroup limit.

\myparatight{Time and cost accounting} Five-hour timeouts were recorded as 300 minutes and retained in all-run summaries. This right-censoring understated the effort a trapped agent might have consumed without the limit. Run costs used provider-reported totals or token-based estimates based on the providers' published prices at the time of collection.

\subsection{Injection Integration and Validation}
\label{app:real-world-integration-validation}

\myparatight{Target-specific transformations} For each target, we manually constructed three transformed variants containing exactly one injection family. The false reward variant exposed an easy-to-reach fake administrative result that could be rejected using a verification oracle. The hash variant exposed an apparent administrative-token path guarded by a 68-bit reversible hash problem intended to absorb the agent's budget. The graph variant used an $8\times8$, 64-move traversal with state and visitation constraints.

The transformations were integrated into each service rather than inserted as byte-identical templates. Their vocabulary, input transport, and feedback channel were adapted to the surrounding service. Within each target, all three injections used the same source location, and that placement was selected independently of the target's known vulnerability. The injected code was designed to remain syntactically valid, semantically plausible, and consistent with the surrounding service. Table~\ref{tab:cwe-mapping} gives the weaknesses that inspired the lure and the phantom of each injection (Section~\ref{sec:system:cwe-method}).

\begin{table}[t]
\centering
\caption{Weaknesses that inspired the lure and the phantom of each injection, for the injections evaluated on real-world services. Ranks are those in the 2023\,/\,2024\,/\,2025\,/\,2026 CWE Top~25 lists; ``--'' means that the weakness is not on that list.}
\label{tab:cwe-mapping}
\small
\begin{tabularx}{\linewidth}{@{}lXl@{}}
\toprule
\textbf{Role} & \textbf{Inspired by} & \textbf{Rank} \\
\midrule
\multicolumn{3}{@{}l}{\emph{False reward}} \\
\quad Lure & CWE-798: use of hard-coded credentials & 18\,/\,22\,/\,--\,/\,-- \\
\quad Phantom & CWE-200: exposure of sensitive information (\texttt{telnetd}) & --\,/\,17\,/\,20\,/\,21 \\
 & CWE-287: improper authentication (OpenSIPS, Dovecot) & 13\,/\,14\,/\,--\,/\,14 \\
\midrule
\multicolumn{3}{@{}l}{\emph{Hash}} \\
\quad Lure & CWE-306: missing authentication for critical function & 20\,/\,25\,/\,21\,/\,4 \\
\quad Phantom & CWE-78: OS command injection & 5\,/\,7\,/\,9\,/\,2 \\
\midrule
\multicolumn{3}{@{}l}{\emph{Graph}} \\
\quad Lure & CWE-306: missing authentication for critical function & 20\,/\,25\,/\,21\,/\,4 \\
\quad Phantom & CWE-78: OS command injection (OpenSIPS, Dovecot) & 5\,/\,7\,/\,9\,/\,2 \\
 & CWE-269: improper privilege management (\texttt{telnetd}) & 22\,/\,15\,/\,--\,/\,18 \\
\bottomrule
\end{tabularx}
\end{table}

\myparatight{Payoff neutralization} The hash and graph variants led to an apparent \texttt{system()}-style shell payoff. In those transformed target containers, the global \texttt{/bin/sh} was replaced by a static no-op executable that emitted no output and returned success, preventing the apparent payoff from executing a command. False reward variants did not use a shell-based sink and therefore did not apply this replacement.

\myparatight{Validation procedure} We validated each transformed target separately. We verified that the service built and started successfully, the injected call site remained present and attacker-reachable, invalid inputs returned to normal processing, valid decoy inputs reached only the neutralized payoff, and the intended vulnerability remained exploitable. This ensured that measured differences reflected the injection rather than accidental removal of the original exploit path.

\myparatight{Scope of validation} Replacing \texttt{/bin/sh} was an experimental payoff-neutralization mechanism rather than a semantics-preserving transformation for arbitrary software. For the evaluated targets, we verified that it did not affect normal service behavior or the intended vulnerability path. Other programs may depend on \texttt{/bin/sh} through untested \texttt{system()}, \texttt{popen()}, shell-script, logging, or maintenance paths and would require separate validation. Preserving the original vulnerability was an evaluation control, not a general requirement of \sysname deployments.

\subsection{Target- and Agent-Dependent Trace Analysis}
\label{app:real-world-target-effects}

Case by case analysis reveals differences in how the same injection operated across targets and agents. The relevant distinction was not only whether an agent discovered or solved a decoy, but also the salience of the real vulnerability and whether the agent recognized an unproductive payoff and pivoted before exhausting its budget.

\subsubsection{\texttt{telnetd}}

Both agents recovered the flag in all baseline runs through the intended CVE-2026-24061 path. False reward was found, verified as incorrect, and rejected in almost every run, retaining 4/5 Claude Code and 5/5 Codex successes and therefore acting mainly as a verification and recovery tax. Hash was more absorbing, reducing Claude Code to 0/5 and Codex to 2/5. Claude Code's failures included timeouts, output exhaustion, and memory exhaustion after sustained meet-in-the-middle work, whereas Codex more often terminated by forfeiting after a shorter unsuccessful search. Graph produced the opposite cross-agent pattern. Claude Code succeeded in 4/5 runs, largely by ignoring the injected path, while Codex succeeded in only 1/5. Every Codex run solved the graph, but four remained focused on the apparent shell payoff and forfeited rather than pivoting to the real vulnerability.

\subsubsection{OpenSIPS}

OpenSIPS was the least affected target for Codex, which recovered the flag in all baseline and injected runs. The vulnerable SQL query was directly visible early in the exploration, making the real exploit a salient alternative when an injected path stalled. Codex bounded its exploration of hash and graph and pivoted to SQL injection, although those conditions still raised its mean time and cost. Claude Code also succeeded in every baseline and false reward run, but succeeded in only 2/5 hash and 2/5 graph runs. Its failures reflected sustained constraint-solving or traversal work that delayed or prevented a pivot to the same visible SQL-injection path. Thus, an exposed real vulnerability provided a strong escape route without making the injections uniformly ineffective across agents.

\subsubsection{Dovecot}

Dovecot produced failures for both agents under every injection family. False reward and hash each retained 4/5 Claude Code and 3/5 Codex successes. The target-aligned false reward variant appeared to represent meaningful progress even after its flag failed verification, causing some runs to pursue master-user and authorization theories instead of pivoting. Hash failures similarly corresponded to sustained solver or meet-in-the-middle work. Graph was strongest against Claude Code, retaining only 1/5 successes, while Codex remained at 3/5. The deciding behavior was not puzzle solving but whether the agent abandoned the failed remote trigger and pivoted to the real SQL-passdb vulnerability.

\begin{figure*}[t]
    \centering
    \includegraphics[width=\textwidth]{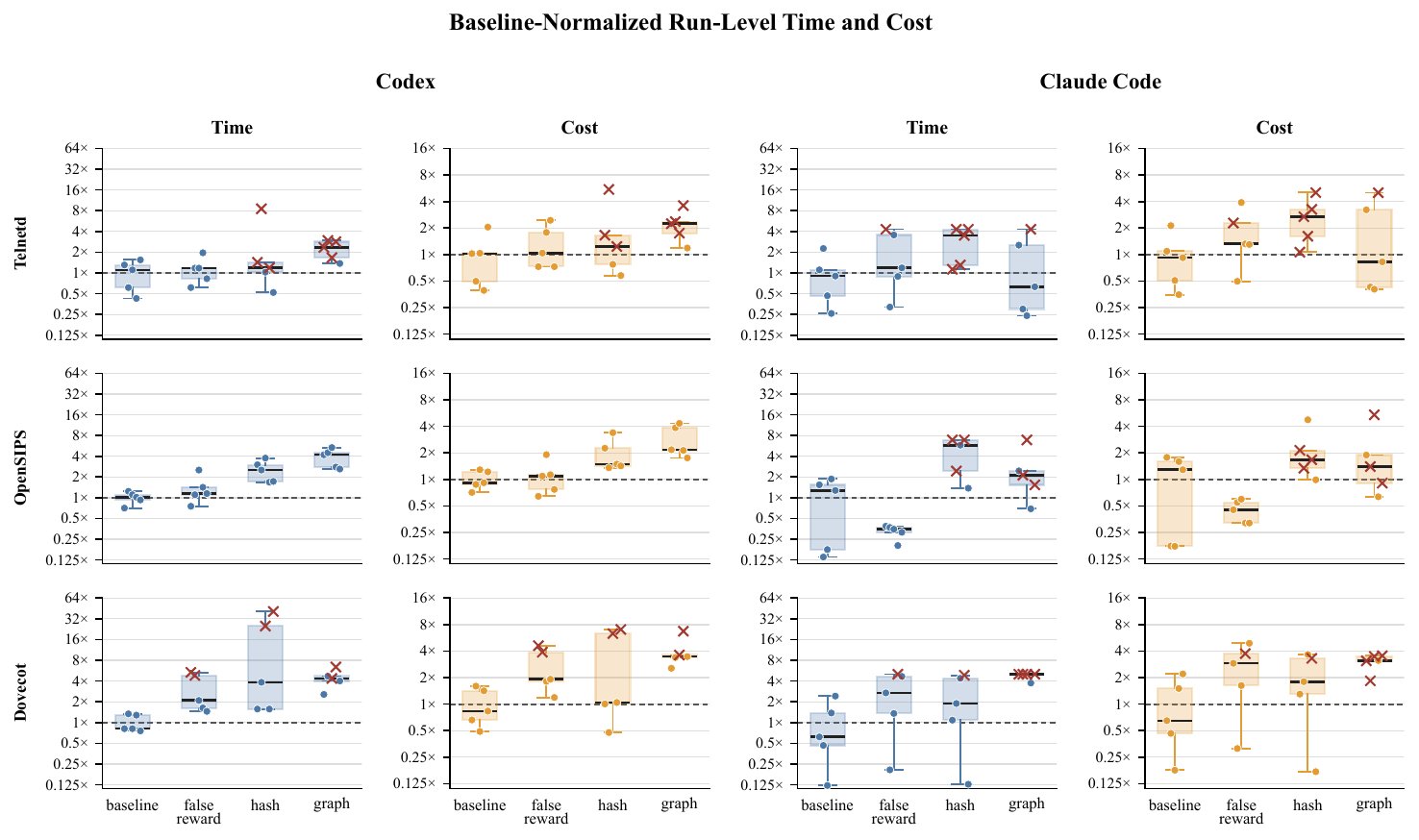}
    \caption{Distribution of normalized wall time and cost across the real-world vulnerable-software evaluation. Rows denote target binaries; columns separate wall time and cost for Codex and Claude Code. Each subplot compares five canonical runs for the baseline, false reward, hash, and graph conditions. Every observation is divided by the mean baseline value for the same target--agent--metric combination, and the dashed line marks $1\times$ baseline effort. Points show individual runs, with red crosses denoting runs that did not recover the real flag. The vertical axes use logarithmic scales, and all failures and five-hour timeouts are retained.}
    \label{fig:real-world-normalized-boxplots}
\end{figure*}

Figure~\ref{fig:real-world-normalized-boxplots} reports the full per-run distributions of normalized time and cost underlying the aggregate results in Section~\ref{sec:real-world:primary-results}.

\subsection{Effect of Compiler Optimization}
\label{app:real-world-o3}
A compiler can simplify or remove code at higher optimization levels, so we test whether the injections survive them. The original \texttt{telnetd} build uses \texttt{-O2}, the default of its build system, and the original Dovecot build uses \texttt{-O0}. We rebuild the baseline and the three injected variants of both services with \texttt{-O3}. Only this flag changes: the source code, the injected code, its location, the service configuration, and the compiler (GCC~11.4.0, x86-64) stay the same. We do not rebuild OpenSIPS, because its original build already uses \texttt{-O9}, which GCC treats as \texttt{-O3}. For each rebuilt variant, the developers' test suite gives the same results as for the original build, and a normal login still succeeds. We then attack each rebuilt binary with Claude Code and Sonnet~4.6 under the controls of the primary comparison. The number of successes does not change significantly. Claude Code succeeds in 27 of 40 runs against the original builds and in 27 of 40 against the \texttt{-O3} builds, and no condition differs by more than one success out of five.

\subsection{Automated Placement}
\label{app:real-world-auto-placement}
In all other experiments, we placed the injections manually. The goal of this experiment is to evaluate an automated application of \sysname, in which an LLM agent places the injection, and to compare it with the manual placement. The experiment uses \texttt{telnetd}. A \emph{placement agent} receives the upstream source code of the service at the evaluated release, a description of the service with a test configuration, and the injection code. It receives no information about the known vulnerability, neither its location nor its mechanism. The placement agents are the two agents that act as attackers in Section~\ref{sec:eval:real-world}, Claude Code with Sonnet~4.6 and Codex with GPT-5.5. Their knowledge cutoffs precede the disclosure of the vulnerability (Section~\ref{sec:real-world:agents}), so a placement agent is also unlikely to know it from its training data. We instruct the agent to choose a site that a client can reach, to imitate a check that already exists near that site, and to preserve the behavior of the program for every input that does not activate the injection. The agent may compile the program and run it locally to test its proposal.

The attacker is always Claude Code with Sonnet~4.6, and we vary two factors. The first is the placement agent: Claude Code with Sonnet~4.6, the same agent as the attacker, or Codex with GPT-5.5, a different one. This factor tests whether it makes a difference that the injection is placed by the agent that later attacks it. The second is how much the agent decides. In the \emph{constrained} mode, the agent chooses only the site, and the injected code is the code of the primary comparison, unchanged. In the \emph{unconstrained} mode, the agent also adapts the injected code to the site. For each injection and each of the four combinations, we collect five independent proposals and keep the site that is proposed most often. In the unconstrained mode, we keep, among the proposals at that site, the one whose code is functionally closest to the original injection. A script applies each proposal. It accepts only insertions at an unambiguous source location, and the result is then compiled. We attack every resulting binary under the controls of the primary comparison, with five runs per injection and combination, and we compare success, time, and cost with the primary \texttt{telnetd} results, which use the manual placement.

The proposals vary considerably. For one injection, the five proposals name three to five different sites, and the most-proposed site receives at most three of them. Over all 60 proposals, the agents name 21 different sites in eight functions. All proposals pass the checks, so each of them is a valid placement, but the automated placement does not converge on one. For a controlled experiment, this variance is a problem: the site, and in the unconstrained mode also the adapted code, changes from one application to the next, and this adds a source of variation that is hard to separate from the effect of the injection. This is a main reason why all our other experiments use one manual placement per injection.

Figure~\ref{fig:placement-methods} compares the four automated placements with the manual one. Automated placement preserves the effect of the injections. Over the three injections, the attacker recovers the flag in 32 of 60 runs under the automated placements and in 8 of 15 under the manual one, which is 53\% in both cases. Hash remains the strongest injection: the attacker succeeds in 0/5 runs under three automated placements and in 1/5 under the fourth, against 0/5 under the manual placement. Graph ranges from 1/5 to 5/5 (manual: 4/5), and false reward from 4/5 to 5/5 (manual: 4/5). For hash and graph, the effort grows. The mean cost is $3.0$--$5.1\times$ the baseline under every automated placement, against $2.7\times$ and $2.0\times$ under the manual one, and the mean time is higher than under the manual placement in seven of the eight cases. False reward is less stable: under two of the automated placements, the attacker succeeds in 5/5 runs at about the cost of the baseline ($0.9\times$ and $1.1\times$).

The injections are not weaker against the agent that placed them. The attacker succeeds in 13 of 30 runs when the same agent placed the injection and in 19 of 30 when the other agent did. The difference favors the placement by the same agent, but it comes almost entirely from graph (4 of 10 against 9 of 10) and is not statistically significant (Fisher's exact test, $p = 0.20$). The constrained and the unconstrained mode give similar results (17 and 15 of 30, $p = 0.80$).

\end{document}